\documentclass[10pt,twocolumn,twoside]{IEEEtran}
\usepackage{amsmath,amsfonts}
\usepackage{algorithmic}
\usepackage{array}
\usepackage[caption=false,font=normalsize,labelfont=sf,textfont=sf]{subfig}
\usepackage{textcomp}
\usepackage{stfloats}
\usepackage{url}
\usepackage{verbatim}
\usepackage{graphicx}
\def\BibTeX{{\rm B\kern-.05em{\sc i\kern-.025em b}\kern-.08em
    T\kern-.1667em\lower.7ex\hbox{E}\kern-.125emX}}
\usepackage{balance}
\usepackage{booktabs}
\usepackage{epstopdf}

\usepackage{relsize}
\usepackage{xcolor}
\usepackage{amssymb,amsbsy,paralist,theorem,bm,ifthen}
\usepackage{ulem}
\usepackage{algorithm}
\usepackage{algorithmic}

\usepackage{multirow}
\usepackage{cite}

\usepackage{placeins}

\DeclareMathAlphabet{\mathbcal}{U}{dutchcal}{m}{n}
\SetMathAlphabet{\mathbcal}{bold}{U}{dutchcal}{b}{n}

\newtheorem{lem}{Lemma}
\newtheorem{prop}{Proposition}

\newtheorem{rem}{Remark}

	\newcommand\Ab{\ensuremath{{\bf A}}}
	
	\newcommand\Bb{\ensuremath{{\bf B}}}
	
	\newcommand\Cb{\ensuremath{{\bf C}}}

	\newcommand\Eb{\ensuremath{{\bf E}}}
	\newcommand\eb{\ensuremath{{\bf e}}}
	\newcommand\Fb{\ensuremath{{\bf F}}}
	
	\newcommand\Gb{\ensuremath{{\bf G}}}
	
	\newcommand\Hb{\ensuremath{{\bf H}}}
	\newcommand\hb{\ensuremath{{\bf h}}}
	\newcommand\Ib{\ensuremath{{\bf I}}}

	\newcommand\Kb{\ensuremath{{\bf K}}}
	
	\newcommand\Lb{\ensuremath{{\bf L}}}
	
	\newcommand\Mb{\ensuremath{{\bf M}}}
	
	\newcommand\Nb{\ensuremath{{\bf N}}}
	\newcommand\nb{\ensuremath{{\bf n}}}

	\newcommand\Qb{\ensuremath{{\bf Q}}}
	
	\newcommand\Rb{\ensuremath{{\bf R}}}
	
	\newcommand\Sb{\ensuremath{{\bf S}}}
	
	\newcommand\Tb{\ensuremath{{\bf T}}}
	
 	\newcommand\Ub{\ensuremath{{\bf U}}}
 	
 	\newcommand\Vb{\ensuremath{{\bf V}}}
 	
	\newcommand\Wb{\ensuremath{{\bf W}}}
	
	\newcommand\Xb{\ensuremath{{\bf X}}}
	\newcommand\xb{\ensuremath{{\bf x}}}
	\newcommand\Yb{\ensuremath{{\bf Y}}}
	\newcommand\yb{\ensuremath{{\bf y}}}

	\newcommand\zerobf{\ensuremath{{\mathbf{0}}}}

 \newcommand\Cbb{\ensuremath{{\mathbb{C}}}}
 
 \newcommand\Ebb{\ensuremath{{\mathbb{E}}}}

 \newcommand\Ccal{\ensuremath{{\mathcal{C}}}}

 \newcommand\Gcal{\ensuremath{{\mathcal{G}}}}
 
 \newcommand\Hcal{\ensuremath{{\mathcal{H}}}}
 \newcommand\hcal{\ensuremath{{\mathbcal{h}}}}

 \newcommand\Jcal{\ensuremath{{\mathcal{J}}}}

 \newcommand\Ncal{\ensuremath{{\mathcal{N}}}}
 \newcommand\ncal{\ensuremath{{\mathbcal{n}}}}

 \newcommand\Pcal{\ensuremath{{\mathcal{P}}}}

 \newcommand\Scal{\ensuremath{{\mathcal{S}}}}
 
 \newcommand\Tcal{\ensuremath{{\mathcal{T}}}}

 \newcommand\Ycal{\ensuremath{{\mathcal{Y}}}}
 \newcommand\ycal{\ensuremath{{\mathbcal{y}}}}

 \newcommand\Crm{\ensuremath{{\mathrm{C}}}}
 
 \newcommand\Drm{\ensuremath{{\mathrm{D}}}}
 \newcommand\drm{\ensuremath{{\mathrm{d}}}}

 \newcommand\Prm{\ensuremath{{\mathrm{P}}}}

 \newcommand\Srm{\ensuremath{{\mathrm{S}}}}

 \newcommand\Wrm{\ensuremath{{\mathrm{W}}}}

 \newcommand\Hf{\ensuremath{{\mathsf{H}}}}

 \newcommand\Tf{\ensuremath{{\mathsf{T}}}}

 \newcommand\xibd{\ensuremath{{\boldsymbol{\xi}}}}     
 \newcommand\varphibd{\ensuremath{{\boldsymbol{\varphi}}}}   

 \newcommand\Gammabd{\ensuremath{{\boldsymbol{\Gamma}}}}    
 \newcommand\Thetabd{\ensuremath{{\boldsymbol{\Theta}}}}    
 \newcommand\Lambdabd{\ensuremath{{\boldsymbol{\Lambda}}}}   
 \newcommand\Pibd{\ensuremath{{\boldsymbol{\Pi}}}}     
 \newcommand\Upsilonbd{\ensuremath{{\boldsymbol{\Upsilon}}}}   
 \newcommand\Phibd{\ensuremath{{\boldsymbol{\Phi}}}}     
 \newcommand\Psibd{\ensuremath{{\boldsymbol{\Psi}}}}     
 \newcommand\Omegabd{\ensuremath{{\boldsymbol{\Omega}}}}    

\newcommand\diag{\ensuremath{{\rm Diag}}}
\newcommand\tr{\ensuremath{{\rm Tr}}}

\newcommand\st    {\ensuremath{{\rm s.t.}}}

\definecolor{darkred}{RGB}{180, 0, 0}
\definecolor{darkblue}{RGB}{0, 0, 180}

\begin{document}
\title{Joint Pilot-and-Data Compression for Fronthaul-Efficient Multiuser Equalization in Massive MIMO-OFDM Systems}
\author{Rui Shi,
        Yanqing Xu, \IEEEmembership{Senior Member, IEEE,}
        and Tsung-Hui Chang, \IEEEmembership{Fellow, IEEE}
        \thanks{\smaller[1] R. Shi and T.-H. Chang are with  the School of Artificial Intelligence, The Chinese University of Hong Kong, Shenzhen 518172, China (email: ruishi@link.cuhk.edu.cn, changtsunghui@cuhk.edu.cn). T.-H. Chang is the corresponding author.}
        \thanks{\smaller[1] Y. Xu is with the School of Electronic and Information Engineering, South China University of Technology, Guangzhou 510641, China (email: xuyanqing@scut.edu.cn).}
		\thanks{\smaller[1] A preliminary version of parts of this work was presented at IEEE SAM 2026 \cite{shi2026compression}.}
		}


\maketitle

\begin{abstract}
    Massive multiple-input multiple-output orthogonal frequency-division multiplexing (MIMO-OFDM) systems generate high-dimensional pilot and data observations, imposing substantial demands on fronthaul capacity. 
    Linear compression-based equalization has shown considerable potential for reducing uplink fronthaul overhead. 
    However, existing schemes primarily focus on compressing data observations and generally assume that channel state information is already available at the baseband unit, leaving the fronthaul overhead associated with pilot forwarding largely unaddressed. 
    In this paper, we investigate joint pilot-and-data compression for uplink channel estimation and multiuser equalization. 
	We first analytically show that frequency-dependent pilot compression can enlarge the effective channel delay spread and impair cyclic-shift-based pilot separation, whereas frequency-dependent data compression provides greater flexibility in accommodating channel frequency selectivity. 
    Motivated by this finding, we propose a heterogeneous compression scheme employing a common pilot compressor across all subcarriers and cluster-wise data compressors. 
    To account for the coupling between channel estimation and data equalization, we develop a reference-based channel estimation framework and formulate a joint compression design problem using a statistical surrogate of the equalization mean-square error. 
	Exploiting the row-space invariance of the problem, we further develop an alternating Riemannian gradient descent algorithm and a low-complexity two-stage alternative.
    Numerical results demonstrate substantial fronthaul savings under the considered signaling model while maintaining competitive multiuser equalization performance.
\end{abstract}



\section{Introduction}

Massive multiple-input multiple-output (MIMO) combined with orthogonal frequency-division multiplexing (OFDM) has become a key technology for broadband multiuser wireless communications \cite{larsson2014massive,bjornson2019massive,chataut2020massive}. 
By exploiting the spatial degrees of freedom of large antenna arrays, massive MIMO-OFDM systems enable simultaneous multiuser transmission over frequency-selective channels \cite{lu2014overview}. 
However, the increasing numbers of antennas and subcarriers also impose substantial demands on signal transport and baseband processing \cite{xu2025distributed}. 
In centralized architectures employing remote radio units (RRUs) and baseband units (BBUs), the high-dimensional received signals are forwarded from the RRUs to the BBUs for further processing \cite{wu2015cloud, li2017decentralized, xu2023low,jeon2019decentralized, sanchez2019decentralized, alegria2021wax}. As the antenna array size and system bandwidth increase, the resulting fronthaul traffic can become a major bottleneck, posing challenges to scalable system deployment.

	\subsection{Related Work}

    To address the fronthaul bottleneck, various signal compression techniques have been investigated. One major direction focuses on nonlinear compression, including quantization- and source-coding-based approaches that exploit statistical correlations among received signals \cite{park2013joint, zhou2014optimized, zhou2016fronthaul, park2025scalable}. 
	More recently, learning-based compression methods have also been developed to explore data-driven compression strategies \cite{sohrabi2022learning, qiao2023learning, qiao2024meta}. 
	Although these approaches can achieve favorable compression performance, sophisticated nonlinear schemes may involve considerable implementation complexity at the RRUs.
	Alternatively, linear compression reduces the dimensionality of received signals through linear transformations, offering a computationally efficient approach to fronthaul reduction. 
	Such techniques have been widely investigated in distributed estimation and information fusion \cite{song2005sensors, schizas2007distributed, zhang2019joint} and subsequently applied to wireless communication systems \cite{liu2015joint}. 
	In particular, the joint design of linear compression and multiuser equalization for massive MIMO-OFDM systems was investigated in \cite{xu2024joint, shi2026compression}, where subcarrier-cluster-wise compression was introduced to accommodate channel frequency selectivity while limiting compressor deployment overhead.

	Despite these advances, existing linear compression-based equalization schemes generally assume that full channel state information (CSI) is already available at the BBU. 
	In practice, however, CSI must first be estimated from received pilot signals, whose forwarding also incurs substantial fronthaul overhead. 
	While compressing pilot signals at the RRU can alleviate this overhead, the induced distortion directly degrades channel estimation quality and, in turn, impairs the subsequent equalization that relies on the estimated CSI. 
	Although the interplay between fronthaul compression and channel estimation has been investigated in \cite{kang2014joint,yu2021frame}, these works mainly characterize the performance loss induced by pilot compression \cite{kang2014joint} or address rate distortion optimization and pilot scheduling \cite{yu2021frame} from an information-theoretic perspective; they do not develop concrete signal compression schemes that jointly account for channel estimation and subsequent multiuser equalization.

	\subsection{Contributions}
    Motivated by the above limitations, this paper investigates joint pilot-and-data compression for fronthaul-efficient channel estimation and multiuser equalization in uplink (UL) massive MIMO-OFDM systems. Unlike existing data-only compression schemes \cite{xu2024joint, shi2026compression}, the proposed framework compresses both pilot and data observations at the RRU while explicitly accounting for their coupled effects on channel estimation and subsequent equalization. The main contributions are summarized as follows.

	\begin{itemize}
		\item \textbf{Heterogeneous pilot-and-data compression design: }
		We analytically reveal that frequency-dependent compression affects pilot and data processing differently: distinct pilot compressors across subcarriers enlarge the effective channel delay spread and impair cyclic-shift-based pilot separation, whereas frequency-dependent data compression better exploits frequency-selective channels.
		We thus propose a heterogeneous scheme with a common pilot compressor and cluster-wise data compressors.

		\item \textbf{Reference-based channel estimation and joint compression formulation: }
		To account for the interdependence between compression design and channel estimation, we develop a reference-based channel estimation framework that combines previously acquired reference observations with current compressed pilot signals to estimate the effective channels required for data equalization. 
		By characterizing the resulting channel estimation errors, we formulate a joint pilot-and-data compression design problem that explicitly accounts for their impact on multiuser equalization. 
		Furthermore, we construct a statistical surrogate of the equalization mean-square error (MSE), enabling the compression matrices to be designed before the current pilot observations become available.

		\item \textbf{Efficient joint compression design algorithms: }
		By exploiting the row-space invariance of the formulated problem, we show that the compression design depends only on the row spaces of the pilot and data compression matrices. 
		This allows us to reformulate the problem over Grassmann manifolds and develop an alternating Riemannian gradient descent (AO-RGD) algorithm for joint optimization. 
		To further reduce computational complexity, we develop a two-stage algorithm that employs principal component analysis (PCA)-based pilot compression followed by cluster-wise Riemannian gradient descent (RGD) for data compression.
		Numerical results demonstrate that the proposed framework substantially reduces fronthaul overhead while maintaining competitive multiuser equalization performance.

	\end{itemize}

	\textbf{Synopsis:} 
	Section II describes the system model and conventional receiver processing.
	Section III presents the proposed scheme and formulates the compression design problem.
	Section IV develops efficient algorithms.
	Section V provides the numerical results.
	Section VI concludes the paper.

	\textbf{Notation:}
	Column vectors and matrices are denoted by boldface lowercase and uppercase letters, respectively.
	$(\cdot)^*$, $(\cdot)^\Tf$, $(\cdot)^\Hf$, $(\cdot)^{-1}$, and $(\cdot)^{\dagger}$ denote the conjugate, transpose, conjugate transpose, inverse, and pseudoinverse, respectively.
	$\tr[\cdot]$ denotes the trace, $\|\cdot\|_2$ and $\|\cdot\|_F$ denote the spectral and Frobenius norms.
	$\circledast$ denotes circular convolution.
	$\lambda_{\min}(\cdot)$ and $\lambda_{\max}(\cdot)$ denote the minimum and maximum eigenvalues, and $\Xb\succeq\zerobf$ ($\Xb\succ\zerobf$) means that $\Xb$ is positive semidefinite (definite).
	$\Ccal\Ncal(\zerobf, \Rb)$ denotes the circularly symmetric complex Gaussian distribution with covariance $\Rb$, and $\Ebb[\cdot]$ denotes expectation.


\section{System Model and Conventional Uplink Receiver Processing}

Consider a multi-carrier massive MIMO system where a base station (BS) equipped with $M$ antennas serves $L$ single-antenna users over $N_{sc}$ subcarriers.
The BS adopts an RRU--BBU architecture, where the received signals are collected at the RRU and then forwarded to the BBU for further processing.
In this work, we focus on signal processing within one coherence slot, which consists of $N_{\Prm}$ pilot symbols and $N_{\Drm}$ data symbols.
The UL channels of all users are assumed to remain invariant within the coherence slot, so that the channel estimates obtained from the pilot symbols can be used for equalizing the data symbols in the same slot.

	\subsection{Pilot Multiplexing and User Separation}
	\label{sec:pilot_separation}

	We consider a system with limited pilot resources, where $L>N_{\Prm}$ and hence multiple users must share pilot symbols. 
	To distinguish users sharing the same pilot symbol, we employ a cyclic-shift-based pilot multiplexing scheme, following the delay-domain multiplexing principle used in UL demodulation reference signals (DMRSs) \cite{elijah2015comprehensive, 3gpp38211}. 
	The user-specific phase rotations across subcarriers correspond to cyclic shifts in the delay domain, thereby shifting the effective channel responses of different users into distinct delay-domain regions.

	Specifically, let $\Pcal_n \subset \{1,\cdots,L\}$ denote the set of users sharing the $n$-th pilot symbol. 
	These sets form a partition of the user population, i.e., $\bigcup_n \Pcal_n=\{1, \ldots, L\}$ and $\Pcal_p \cap \Pcal_q=\emptyset, \forall p \neq q$.
	Then, the received signal $\yb_j^{\Prm}[n] \in \mathbb{C}^{M \times 1}$ on the $n$-th pilot symbol at the $j$-th subcarrier is given by  
	\begin{equation}
		\begin{aligned}  
			\yb_j^{\Prm}[n]
			& = 
			\mathsmaller{\sum\limits_{\ell \in \Pcal_n}^{}}
			e^{i 2 \pi \theta_{\ell} (j-1) / N_{sc}}
			\hb_{\ell,j} 
			+ 
			\nb_j^{\Prm}[n],
		\end{aligned} \label{eq. pilot-model-per-subcarrier}%
	\end{equation}
	where $\theta_{\ell}$ is the cyclic-shift parameter for user $\ell$, $\hb_{\ell,j} \in \Cbb^{M \times 1}$ is user $\ell$'s channel on subcarrier $j$, and $\nb_j^{\Prm}[n] \sim \Ccal\Ncal(\zerobf, \sigma_{j,\Prm}^2 \Ib_M)$ is the additive complex Gaussian noise on subcarrier $j$ during the $n$-th pilot symbol.
	In this work, we consider that the channel has a finite support in the delay domain.
	Specifically, $\hb_{\ell,j}$ can be expressed as the $N_{sc}$-point DFT of its delay-domain channel taps, i.e.,
	\begin{equation}
		\begin{aligned}  
			\hb_{\ell,j}
			=
			\mathsmaller{\sum\limits_{\tau=0}^{T_\ell-1}}
			\widetilde{\hb}_{\ell,\tau}
			e^{- i 2\pi(j-1)\tau/N_{sc}},
		\end{aligned} \label{eq. delay support}
	\end{equation}
	where $T_\ell$ denotes the number of delay-domain channel taps and $\widetilde{\hb}_{\ell,\tau}\sim\Ccal\Ncal(\zerobf,\widetilde{\Rb}_{\ell,\tau})$ is the $\tau$-th delay tap of user $\ell$.
	Here, $\widetilde{\Rb}_{\ell,\tau}\in\Cbb^{M\times M}$ denotes the covariance matrix of $\widetilde{\hb}_{\ell,\tau}$.

	After receiving the pilot signals, the RRU directly forwards $\yb_j^{\Prm}[n]$, $\forall j,n$, to the BBU for further channel estimation.
	Specifically, by stacking the received signals across all subcarriers, we obtain $\Yb^{\Srm\Prm}[n] = [\yb_1^{\Prm}[n], \cdots, \yb_{N_{sc}}^{\Prm}[n]]$, which can be expressed as
	\begin{equation}
		\begin{aligned}
			\Yb^{\Srm\Prm}[n]
			= 
			\mathsmaller{\sum\limits_{\ell \in \Pcal_n}^{}}
			\Hb_{\ell}^{\Srm}
			\Thetabd_{\ell} 
			+ 
			\Nb^{\Srm\Prm}[n],
		\end{aligned} \label{eq. pilot-model}
	\end{equation}%
	where $\Thetabd_{\ell} = \diag \big(1, e^{i 2 \pi \theta_{\ell} / N_{sc}} , \cdots, e^{i 2 \pi \theta_{\ell}(N_{sc}-1) / N_{sc}}\big)$ is the diagonal phase-shift matrix for user $\ell$, $\Hb_{\ell}^{\Srm} = \big[\hb_{\ell,1}, \cdots, \hb_{\ell,N_{sc}}\big]$, and $\Nb^{\Srm\Prm}[n] = \big[\nb_1^{\Prm}[n], \cdots, \nb_{N_{sc}}^{\Prm}[n]\big]$.

	By transforming $\Yb^{\Srm\Prm}[n]$ into the delay domain, the pilot components of different users become separable through an appropriate windowing operation.
	The separated pilot components are then transformed back into the frequency domain for subsequent per-user channel estimation.
	Here, the separated pilot signal for a specific user $k\in\Pcal_n$ can be expressed as
	\begin{equation}
		\begin{aligned}
			\Yb_{k}^{\Srm\Wrm}
			& =
			\mathsmaller{\sum\limits_{ \ell \in \Pcal_n }}
			\Hb_{\ell}^{\Srm}
			\Thetabd_\ell
			\Thetabd_k^\Hf
			\Omegabd_{k}
			+
			\Nb^{\Srm\Prm}[n] 
			\Thetabd_k^\Hf 
			\Omegabd_{k},
		\end{aligned} \label{eq. per-user pilot-model}%
	\end{equation}
	where $\Omegabd_{k} = \Fb^\Hf \widetilde{\Omegabd}_{k}\Fb / N_{sc}$, $\widetilde{\Omegabd}_{k} = \diag\big( \widetilde{\omega}_{k,1}, \cdots, \widetilde{\omega}_{k,N_{sc}}\big)$ is the delay-domain windowing matrix for user $k$ and $\Fb \in \Cbb^{N_{sc} \times N_{sc}}$ is the discrete Fourier transform (DFT) matrix. 
	As shown in \eqref{eq. per-user pilot-model}, the inter-user interference from other users sharing the same pilot symbol is suppressed by the windowing matrix $\Omegabd_k$.
	In the subsequent analysis, we assume perfect user separation, which holds when the cyclic shifts $\{\theta_\ell\}_{\ell\in\Pcal_n}$ are distinct multiples of $N_{sc}/|\Pcal_n|$ and each user's delay-domain channel support lies within $N_{sc}/|\Pcal_n|$ taps, so that the window $\widetilde{\Omegabd}_k$ can perfectly preserve user $k$'s response and remove those of the other users in $\Pcal_n$.

	For compact notation, we define 
	\begin{equation}  
		\begin{aligned}  
			\Bb_{\ell,k}
			\triangleq 
			\Thetabd_\ell 
			\Thetabd_k^\Hf 
			\Omegabd_{k}
		\end{aligned} \label{eq. Bld}%
	\end{equation}
	and it follows that $\Bb_{k,k}=\Omegabd_k$ since $\Thetabd_k \Thetabd_k^\Hf = \Ib_{N_{sc}}$. 
	Then, the separated pilot signal for user $k$ can be rewritten as
	\begin{equation}
		\begin{aligned}
			\Yb_{k}^{\Srm\Wrm}
			& =
			\mathsmaller{\sum\limits_{ \ell \in \Pcal_n }}
			\Hb_{\ell}^{\Srm}
			\Bb_{\ell,k}
			+
			\Nb_{k}^{\Srm\Prm}
			\Bb_{k,k},
		\end{aligned} \label{eq. per-user pilot-model compact}%
	\end{equation}
	where $\Nb_{k}^{\Srm\Prm} \triangleq \Nb^{\Srm\Prm}[n] \Thetabd_k^\Hf$. 
	Since $\Thetabd_k$ is a unit-modulus diagonal matrix, $\Nb_{k}^{\Srm\Prm}$ has the same column-wise distribution as $\Nb^{\Srm\Prm}[n]$ owing to the circular symmetry of the complex Gaussian noise.
	Denoting the $j$-th column of $\Nb_{k}^{\Srm\Prm}$ by $\nb_{k,j}^{\Prm}$, we have $\nb_{k,j}^{\Prm} \sim \Ccal\Ncal(\zerobf, \sigma_{j,\Prm}^2 \Ib_{M})$.

	\subsection{Conventional LMMSE Channel Estimation}
	\label{sec:conventional_lmmse_channel_estimation}

	Based on the separated pilot signal $\Yb_{k}^{\Srm\Wrm}$, the BBU estimates the channel of user $k$ on each subcarrier. 
	Specifically, the separated pilot observation on the $j$-th subcarrier is given by
	\begin{equation}
		\begin{aligned}
			\yb_{k,j}^{\Wrm}
			& =
			\mathsmaller{\sum\limits_{p=1}^{N_{sc}}}
			\Big(
				\mathsmaller{\sum\limits_{ \ell \in \Pcal_n }}
				b_{\ell,k}^{(p,j)}
				\hb_{\ell,p}
				+
				b_{k,k}^{(p,j)}
				\nb_{k,p}^{\Prm}
			\Big),
		\end{aligned} \label{eq. per-user pilot-model per-subcarrier}%
	\end{equation}
	where $b_{\ell,k}^{(p,j)}$ is the $(p,j)$-th element of $\Bb_{\ell,k}$.
	We emphasize that the channel components from subcarriers other than $j$ in \eqref{eq. per-user pilot-model per-subcarrier} arise from the frequency-domain coupling introduced by the delay-domain windowing operation.

	In this work, we employ a linear minimum mean-square error (LMMSE) channel estimator $\Gb_{k,j}\in\Cbb^{M\times M}$ to recover $\hb_{k,j}$ from $\yb_{k,j}^{\Wrm}$ by solving
	\begin{equation}
		\begin{aligned}  
			\min_{\Gb_{k,j}}
			& \quad	
			\Ebb
			\big[
				\big\| 
					\hb_{k,j}
					-
					\Gb_{k,j}
					\yb_{k,j}^{\Wrm}
				\big\|^2
			\big].
		\end{aligned} \label{eq. LMMSE Channel Estimation}%
	\end{equation}
	By the first-order optimality condition, the solution of problem \eqref{eq. LMMSE Channel Estimation} is given by
	\begin{equation}
		\begin{aligned}  
			\Gb_{k,j}
			=
			\Sb_{k,j}
			\Tb_{k,j}^{-1},
		\end{aligned} 
		\label{eq. LMMSE Channel Estimator}
	\end{equation}
	where $\Sb_{k,j}\triangleq\Ebb[\hb_{k,j}(\yb_{k,j}^{\Wrm})^{\Hf}]$ and $\Tb_{k,j}\triangleq\Ebb[\yb_{k,j}^{\Wrm}(\yb_{k,j}^{\Wrm})^{\Hf}]$ are given by
	\begin{subequations}
		\begin{align}
			\Sb_{k,j}
			& =
			\mathsmaller{\sum\limits_{q=1}^{N_{sc}}}
			(b_{k,k}^{(q,j)})^*
			\Rb_{k;j,q},
			\\
			\Tb_{k,j}
			& =
			\mathsmaller{\sum\limits_{ \ell \in \Pcal_n }}
			\mathsmaller{\sum\limits_{p,q=1}^{N_{sc}}}
			b_{\ell,k}^{(p,j)}
			(b_{\ell,k}^{(q,j)})^*
			\Rb_{\ell;p,q} 
			+
			\mathsmaller{\sum\limits_{p=1}^{N_{sc}}}
			\sigma_{p,\Prm}^2 
			|b_{k,k}^{(p,j)}|^2
			\Ib_M,
		\end{align}
	\end{subequations}
	where $\Rb_{\ell;p,q} \triangleq \Ebb \big[ \hb_{\ell,p} \hb_{\ell,q}^{\Hf} \big]$ denotes user $\ell$'s channel covariance matrix between subcarrier $p$ and $q$.
	Here, we assume that the channels of different users are mutually uncorrelated.
	The resulting channel estimate is $\widehat{\hb}_{k,j} = \Gb_{k,j} \yb_{k,j}^{\Wrm}$, and stacking the channel estimates of all users on subcarrier $j$ yields
	\begin{equation}
		\begin{aligned}
			\widehat{\Hb}_{j}
			=
			\big[ 
				\widehat{\hb}_{1,j},
				\cdots,
				\widehat{\hb}_{L,j}
			\big].
		\end{aligned} \label{eq. channel-estimation-all-users}
	\end{equation}

	For subsequent data equalization, we further define $\Delta\hb_{k,j}\triangleq\hb_{k,j}-\widehat{\hb}_{k,j}$.
	Its covariance matrix $\Cb_{k,j} \triangleq \Ebb\big[ \Delta \hb_{k,j} \Delta \hb_{k,j}^\Hf\big]$ is given by
	\begin{equation}
		\begin{aligned}  
			\Cb_{k,j}
			=
			\Rb_{k,j} 
			-
			\Sb_{k,j}
			\Tb_{k,j}^{-1}
			\Sb_{k,j}^\Hf.
		\end{aligned} \label{eq. Channel Estimation Error Covariance}%
	\end{equation}
	where $\Rb_{k,j} \triangleq \Rb_{k;j,j}$ for notational simplicity.

	\subsection{Data Equalization}

	For notational simplicity, we focus on a generic data symbol and omit the data-symbol index.
	The received data signal $\yb_{j}^{\Drm}\in\Cbb^{M\times 1}$ on the $j$-th subcarrier is given by
	\begin{subequations}
		\begin{align}
			\yb_{j}^{\Drm}
			& = 
			\Hb_{j}
			\xb_{j}^{\Drm}
			+
			\nb_{j}^{\Drm}
			\\
			& =
			\widehat{\Hb}_{j}
			\xb_{j}^{\Drm}
			+
			\Delta \Hb_{j}
			\xb_{j}^{\Drm}
			+
			\nb_{j}^{\Drm},
		\end{align} \label{eq. data-model}
	\end{subequations}
	where $\Hb_j=\big[\hb_{1,j},\cdots,\hb_{L,j}\big]$ and $\Delta\Hb_j\triangleq\Hb_j-\widehat{\Hb}_j$ denote the channel matrix and channel estimation error matrix on subcarrier $j$, respectively.
	The transmitted data $\xb_j^{\Drm}\in\Cbb^{L\times 1}$ satisfies $\Ebb\big[\xb_j^{\Drm}(\xb_j^{\Drm})^{\Hf}\big]=\Ib_L$, while $\nb_j^{\Drm}\sim\Ccal\Ncal(\zerobf,\sigma_{j,\Drm}^2\Ib_M)$ is the additive complex Gaussian noise.

	The equalization matrix $\Wb_j\in\Cbb^{L\times M}$ on the $j$-th subcarrier is designed by minimizing the equalization MSE:
	\begin{equation}
		\begin{aligned}
			\min_{\Wb_{j}}
			& \ 
			\Ebb
			\big[
				\big\|
					\xb_{j}^{\Drm}
					-
					\Wb_{j} \yb_{j}^{\Drm}
				\big\|^2
				\mid
				\widehat{\Hb}_{j}
			\big],
		\end{aligned} \label{eq. LMMSE-equalization Problem}
	\end{equation}
	and the corresponding LMMSE equalizer is given by
	\begin{equation}
		\begin{aligned}
			\Wb_{j}
			& =
			\widehat{\Hb}_{j}^\Hf
			\big(
				\widehat{\Hb}_{j}
				\widehat{\Hb}_{j}^\Hf
				+
				\mathsmaller{\sum\limits_{\ell=1}^{L}}
				\Cb_{\ell,j}
				+
				\sigma_{j,\Drm}^2 \Ib_M
			\big)^{-1}.
		\end{aligned} \label{eq. LMMSE-equalizer}
	\end{equation}
	The estimated data signal is $\widehat{\xb}_{j}^{\Drm} = \Wb_{j} \yb_{j}^{\Drm}$.
	
    \subsection{Fronthaul Bottlenecks and Data-Only Compression}
    
    In the conventional UL receiver, forwarding the full-dimensional pilot and data observations from the RRU to the BBU requires $MN_{sc}(N_\Prm+N_\Drm)$ complex values per coherence slot. 
	To reduce this overhead, linear data-only compression (DC) has been investigated in \cite{xu2024joint, shi2026compression}, where the received data signals are compressed before fronthaul transmission, while the pilots remain uncompressed for channel estimation.
    
    Following \cite{xu2024joint, shi2026compression}, we consider a cluster-wise data compression scheme, where the $N_{sc}$ subcarriers are partitioned into $C$ disjoint clusters $\{\Jcal_c\}_{c=1}^{C}$. After obtaining CSI from the forwarded pilot observations, the BBU designs a compression matrix $\Vb_c^\Drm\in\mathbb C^{r_\Drm\times M}$ for each cluster, where $r_\Drm<M$ is the data compression dimension. 
	The resulting matrices are deployed at the RRU to compress the data observations according to \eqref{eq. data-only compressed signal}, followed by low-dimensional equalization at the BBU. 
	Such cluster-wise compressor sharing balances frequency-domain adaptivity and matrix deployment overhead.
	For notational clarity, we append the cluster index $c$ to the subcarrier-dependent quantities, i.e., $\yb_{j}^{\Drm} \rightarrow \yb_{c_j}^{\Drm}$.
	Accordingly, the compressed data signal on subcarrier $c_j\in\Jcal_c$ is given by
	\begin{equation}
		\begin{aligned}
			\boldsymbol{\ycal}_{c_j}^{\Drm}
			=
			\Vb_c^{\Drm}
			\yb_{c_j}^{\Drm}.
		\end{aligned}
		\label{eq. data-only compressed signal}
	\end{equation}
    
    Although DC substantially reduces data-related fronthaul traffic, the forwarding of full-dimensional pilot observations still incurs an overhead of $MN_{sc}N_\Prm$ complex values per coherence slot. This motivates the joint compression of pilot and data observations developed in the next section.


\section{Proposed Pilot-and-Data Compression Scheme}

In this section, we propose a \textbf{pilot-and-data compression} (PDC) scheme, in which both the received pilot and data signals are compressed at the RRU before fronthaul transmission to the BBU.
The compression structure and fronthaul efficiency of the PDC scheme are first discussed, followed by the corresponding compression-based channel estimation and data equalization.
The joint pilot-and-data compression design is then formulated.

	\subsection{Pilot-and-Data Compression}

	The key extension of the PDC scheme relative to the DC scheme is that the received pilot signals are also compressed at the RRU before fronthaul transmission.
	As a natural starting point, we extend the DC scheme to pilot compression by adopting the same subcarrier partition $\{\Jcal_c\}_{c=1}^{C}$ used for data compression.
	Specifically, let $\Vb_c^{\Prm}\in\Cbb^{r_{\Prm}\times M}$ denote the pilot compression matrix associated with the $c$-th cluster, where $r_{\Prm}<M$.
	For a subcarrier $c_j\in\Jcal_c$, the compressed pilot signal on the $n$-th pilot symbol is given by
	\begin{equation}
		\begin{aligned}
			\boldsymbol{\ycal}_{c_j}^{\Prm}[n]
			=
			\Vb_c^{\Prm}
			\yb_{c_j}^{\Prm}[n].
		\end{aligned}
		\label{eq. PDC compressed pilot}
	\end{equation}
	Accordingly, both the pilot and data signals are forwarded to the BBU in compressed form.

	\subsection{Compression Structure}
	\label{sec: Compression Structure}

	In the preliminary PDC architecture, the pilot compression matrix $\Vb_c^{\Prm}$ is allowed to vary across different subcarrier clusters.
	However, unlike the data signals, the multiplexed pilot signals must undergo delay-domain windowing for user separation before channel estimation, and the following proposition characterizes the effect of cluster-dependent pilot compression on the delay-domain channel structure.

	\begin{prop}
		\label{prop: Delay-Spread Property}
		\rm
		Cluster-dependent pilot compression can increase the delay spread of the compressed channel.
		Such delay-spread enlargement can be avoided by sharing a common pilot compression matrix across all clusters.
	\end{prop}

	\textit{Proof:} See Appendix~\ref{app: Delay-Spread Property}.
	
	Proposition~\ref{prop: Delay-Spread Property} has a direct implication for cyclic-shift-based pilot separation. 
	User-specific phase shifts place the effective channel responses of users sharing the same pilot symbol into different delay-domain regions.
	If pilot compression enlarges the delay support of these responses, the shifted responses may overlap more significantly, thereby degrading the effectiveness of the subsequent windowing-based user separation; this effect is numerically analyzed in Section~\ref{sec. Delay-Domain Effect of the Pilot Compression Structure} to illustrate its practical impact on channel estimation performance.

	Therefore, we consider a heterogeneous compression structure for the proposed PDC scheme, which employs a common pilot compression matrix across all clusters while retaining the cluster-wise data compression structure.
	Specifically, the pilot compression matrices satisfy
	\begin{equation}
		\begin{aligned}
			\Vb^{\Prm}
			\triangleq
			\Vb_1^{\Prm}
			=
			\cdots
			=
			\Vb_C^{\Prm},
		\end{aligned}
		\label{eq. common pilot compression}
	\end{equation}
	while $\Vb_c^{\Drm}$ is applied to the data signals on subcarriers $c_j\in\Jcal_c$.

	With the above compression structure, we further illustrate the fronthaul efficiency of the proposed PDC scheme.
	The fronthaul cost ($\textrm{FC}$) is measured by the number of complex values exchanged between the RRU and BBU within one coherence slot, which consists of the signals forwarded on all subcarriers and the compression matrices deployed at the RRU.
	The conventional scheme forwards the full-dimensional pilot and data signals, the DC scheme forwards the full-dimensional pilot signals and the compressed data signals with $C$ data compression matrices deployed, and the PDC scheme forwards both the compressed pilot and data signals with one common pilot compression matrix and $C$ data compression matrices deployed.
	Accordingly, the fronthaul costs of these schemes are given by
	\begin{subequations}
		\begin{align}
			\textrm{FC}_{\mathrm{conv}}
			& =
			N_{sc} M (N_\Prm + N_\Drm),
			\label{eq. fronthaul cost conv}
			\\
			\textrm{FC}_{\Drm\Crm}
			& =
			C M r_\Drm + N_{sc} (M N_\Prm + r_\Drm N_\Drm),
			\label{eq. normalized fronthaul cost DC}
			\\
			\textrm{FC}_{\Prm\Drm\Crm}
			& =
			M (r_\Prm + C r_\Drm) + N_{sc} (r_\Prm N_\Prm + r_\Drm N_\Drm),
			\label{eq. normalized fronthaul cost PDC}
		\end{align}
		\label{eq. normalized fronthaul costs}%
	\end{subequations}
	where the first terms in \eqref{eq. normalized fronthaul cost DC} and \eqref{eq. normalized fronthaul cost PDC} account for the deployment of the compression matrices, and the second terms account for the forwarded pilot and data signals.
	For example, with $M=128$, $N_{sc}=128$, $C=2$, $L=r_\Prm=r_\Drm=32$, $N_\Prm=8$ and $N_\Drm=12$, $\textrm{FC}_{\Drm\Crm}$ and $\textrm{FC}_{\Prm\Drm\Crm}$ amount to $57.50\%$ and $28.75\%$ of $\textrm{FC}_{\mathrm{conv}}$, respectively, which demonstrates the substantial fronthaul saving of the PDC scheme.

	\subsection{Compression-Based Signal Processing}

	For fixed $\Vb^{\Prm}$ and $\{\Vb_c^{\Drm}\}_{c=1}^{C}$, the corresponding PDC receiver processing is characterized as follows.

		\subsubsection{Compression-Based Channel Estimation}

		For a given pilot compression matrix $\Vb^{\Prm}$, the separated compressed pilot observation is $\boldsymbol{\ycal}_{k,c_j}^{\Wrm}=\Vb^{\Prm}\yb_{k,c_j}^{\Wrm}$ for user $k$ on subcarrier $c_j\in\Jcal_c$.
		Since data equalization is performed after compression by $\Vb_c^{\Drm}$, the relevant channel quantity is the data-compressed channel $\boldsymbol{\hcal}_{k,c_j}^{\Drm}\triangleq\Vb_c^{\Drm}\hb_{k,c_j}\in\Cbb^{r_{\Drm}\times 1}$ rather than $\hb_{k,c_j}$.
		Following the LMMSE channel estimation in Section~\ref{sec:conventional_lmmse_channel_estimation}, a natural extension is to estimate $\boldsymbol{\hcal}_{k,c_j}^{\Drm}$ directly from the compressed pilot observation by solving
		\begin{equation}
			\begin{aligned}
				\min_{\boldsymbol{\Gcal}_{k,c_j}}
				\ &
				\Ebb
				\big[
					\big\|
						\boldsymbol{\hcal}_{k,c_j}^{\Drm}
						-
						\boldsymbol{\Gcal}_{k,c_j}
						\boldsymbol{\ycal}_{k,c_j}^{\Wrm}
					\big\|_2^2
				\big],
			\end{aligned}
			\label{eq. PDC direct compressed LMMSE CE}
		\end{equation}
		where $\boldsymbol{\Gcal}_{k,c_j}\in\Cbb^{r_{\Drm}\times r_{\Prm}}$ denotes the compressed-domain channel estimator.
		However, although \eqref{eq. PDC direct compressed LMMSE CE} is well defined for given compression matrices, the resulting channel estimate is not available when these matrices need to be designed for the current UL coherence slot.
		In particular, $\Vb^{\Prm}$ must be deployed at the RRU before the current pilot observations can be forwarded to the BBU, so designing it based on those observations results in a circular dependency.

		\begin{rem}
			\rm
			In practice, the compression matrices can be designed using reference signals received prior to the UL coherence slot in which they are applied.
			The BBU can exploit the most recently received sounding reference signals (SRSs) or DMRS observations from preceding UL coherence slots to compute $\Vb^{\Prm}$ and $\{\Vb_c^{\Drm}\}$, which are then deployed at the RRU for subsequent pilot and data compression.
			This implementation relies on the temporal correlation of the UL channel over neighboring coherence slots.
		\end{rem}

		Therefore, we consider a reference-based channel estimation scheme for the proposed PDC scheme.
		Specifically, denote $\yb_{k,c_j}^{\Wrm,\mathrm{ref}}\in\Cbb^{M\times 1}$ as the full-dimensional reference pilot observation after windowing-separation for user $k$ on subcarrier $c_j\in\Jcal_c$, which is given by
		\begin{equation}
			\begin{aligned}
				\yb_{k,c_j}^{\Wrm,\mathrm{ref}}
				=
				\mathsmaller{\sum\limits_{d=1}^{C}}
				\mathsmaller{\sum\limits_{p=1}^{|\Jcal_d|}}
				\Big(
					\mathsmaller{\sum\limits_{\ell\in\Pcal_n}}
					b_{\ell,k}^{(d_p,c_j)}
					\hb_{\ell,d_p}^{\mathrm{ref}}
					+
					b_{k,k}^{(d_p,c_j)}
					\nb_{k,d_p}^{\Prm,\mathrm{ref}}
				\Big),
			\end{aligned} \label{eq. per-user pilot-model per-subcarrier ref}%
		\end{equation}
		where $\hb_{k,d_p}^{\mathrm{ref}}$ and $\nb_{k,d_p}^{\Prm,\mathrm{ref}}$ are the channel and independent noise associated with the reference signal on subcarrier $d_p\in\Jcal_d$, respectively.
		We assume the reference and current pilot noises are independent and share the same statistics.
		As the reference observations are acquired in preceding coherence slots, the reference and current channel realizations may differ.
		We account for temporal channel evolution using the innovation-based model in \cite{truong2013effects,chopra2017performance,liu2018massive}:
		\begin{equation}
			\begin{aligned}
				\hb_{k,c_j}
				=
				\varrho_{k,c_j}
				\hb_{k,c_j}^{\mathrm{ref}}
				+
				\bar{\varrho}_{k,c_j}
				\xibd_{k,c_j},
			\end{aligned}
			\label{eq. temporal channel evolution}
		\end{equation}
		where $\varrho_{k,c_j}$ is the temporal correlation coefficient and $\bar{\varrho}_{k,c_j}=\sqrt{\smash{1-\varrho_{k,c_j}^2}\vphantom{\varrho^2}}$. 
		As in \cite{truong2013effects}, we consider $\varrho_{k,c_j}=J_0(2\pi f_{D,k,c_j}\Delta t)$, where $J_0(\cdot)$ is the zeroth-order Bessel function of the first kind, $\Delta t$ denotes the time interval and $f_{D,k,c_j}=v_k f_{c_j}/\bar{v}$ is the Doppler shift of user $k$ on subcarrier $c_j$, where $v_k$ is the velocity of user $k$, $f_{c_j}$ is the carrier frequency and $\bar{v}$ is the speed of light.
		$\xibd_{k,c_j} \in \Cbb^{M \times 1}$ is the independent innovation component satisfying $\Ebb[\xibd_{k,c_j}(\xibd_{k,d_p})^{\Hf}] = \Ebb[\hb_{k,c_j}^{\mathrm{ref}} (\hb_{k,d_p}^{\mathrm{ref}})^{\Hf}] = \Rb_{k;c_j,d_p}^{\mathrm{ref}}$, $\forall c_j,d_p$.
		Thus, $\Rb_{k;c_j,d_p}$ can be written as
		\begin{equation}
			\begin{aligned}
				\Rb_{k;c_j,d_p}
				=
				\big(
					\varrho_{k,c_j}
					\varrho_{k,d_p}
					+
					\bar{\varrho}_{k,c_j}
					\bar{\varrho}_{k,d_p}
				\big)
				\Rb_{k;c_j,d_p}^{\mathrm{ref}}.
			\end{aligned}
		\end{equation}
		Similarly, we assume that the reference channels and innovation components of different users are mutually uncorrelated.

		Based on $\yb_{k,c_j}^{\Wrm,\mathrm{ref}}$, the reference-based estimate of the current channel and the current pilot residual are given by
		\begin{subequations}
			\begin{align}
				\widehat{\hb}_{k,c_j}^{\mathrm{ref}}
				&\triangleq
				\varrho_{k,c_j}
				\Sb_{k,c_j}^{\mathrm{ref}}
				(\Tb_{k,c_j}^{\mathrm{ref}})^{-1}
				\yb_{k,c_j}^{\Wrm,\mathrm{ref}},
				\\
				\bar{\yb}_{k,c_j}^{\Wrm, \textrm{res}}
				&\triangleq
				\yb_{k,c_j}^{\Wrm}
				-
				\Qb_{k,c_j}
				(\Tb_{k,c_j}^{\mathrm{ref}})^{-1}
				\yb_{k,c_j}^{\Wrm,\mathrm{ref}},
			\end{align}
			\label{eq. PDC reference estimate and innovation}%
		\end{subequations}
		where $\Sb_{k,c_j}^{\mathrm{ref}}\triangleq\Ebb[\hb_{k,c_j}^{\mathrm{ref}}(\yb_{k,c_j}^{\Wrm,\mathrm{ref}})^{\Hf}]$ and $\Tb_{k,c_j}^{\mathrm{ref}}\triangleq\Ebb[\yb_{k,c_j}^{\Wrm,\mathrm{ref}}(\yb_{k,c_j}^{\Wrm,\mathrm{ref}})^{\Hf}]$ are given by
		\begin{subequations}
			\begin{align}
				\Sb_{k,c_j}^{\mathrm{ref}}
				&=
				\mathsmaller{\sum\limits_{d=1}^{C}}
				\mathsmaller{\sum\limits_{p=1}^{|\Jcal_d|}}
				(b_{k,k}^{(d_p,c_j)})^*
				\Rb_{k;c_j,d_p}^{\mathrm{ref}},
				\\
				\Tb_{k,c_j}^{\mathrm{ref}}
				&=
				\mathsmaller{\sum\limits_{\ell\in\Pcal_n}}
				\mathsmaller{\sum\limits_{d,g=1}^{C}}
				\mathsmaller{\sum\limits_{p=1}^{|\Jcal_d|}}
				\mathsmaller{\sum\limits_{q=1}^{|\Jcal_g|}}
				b_{\ell,k}^{(d_p,c_j)}
				(b_{\ell,k}^{(g_q,c_j)})^*
				\Rb_{\ell;d_p,g_q}^{\mathrm{ref}}
				\notag\\
				&\quad+
				\mathsmaller{\sum\limits_{d=1}^{C}}
				\mathsmaller{\sum\limits_{p=1}^{|\Jcal_d|}}
				\sigma_{d_p,\Prm}^2
				|b_{k,k}^{(d_p,c_j)}|^2
				\Ib_M.
			\end{align}
		\end{subequations}
		Moreover, $\Qb_{k,c_j}\triangleq\Ebb[\yb_{k,c_j}^{\Wrm}(\yb_{k,c_j}^{\Wrm,\mathrm{ref}})^{\Hf}]$ is given by
		\begin{equation}
			\begin{aligned}
				\Qb_{k,c_j}
				\!=\!\!\!
				\mathsmaller{\sum\limits_{\ell\in\Pcal_n}}
				\mathsmaller{\sum\limits_{d,g=1}^{C}}
				\mathsmaller{\sum\limits_{p=1}^{|\Jcal_d|}}
				\mathsmaller{\sum\limits_{q=1}^{|\Jcal_g|}}
				b_{\ell,k}^{(d_p,c_j)}
				(b_{\ell,k}^{(g_q,c_j)})^*
				\varrho_{\ell,d_p}
				\Rb_{\ell;d_p,g_q}^{\mathrm{ref}}.
			\end{aligned}
		\end{equation}

		Accordingly, the reference-based channel estimation for the data-compressed channel is performed by solving
		\begin{equation}
			\begin{aligned}
				\min_{\boldsymbol{\Gcal}_{k,c_j}}
				\ &
				\Ebb
				\Big[
					\big\|
						\big(
							\boldsymbol{\hcal}_{k,c_j}^{\Drm}
							-
							\Vb_c^{\Drm}
							\widehat{\hb}_{k,c_j}^{\mathrm{ref}}
						\big)
						-
						\boldsymbol{\Gcal}_{k,c_j}
						\Vb^{\Prm}
						\bar{\yb}_{k,c_j}^{\Wrm, \textrm{res}}
					\big\|_2^2
				\Big],
			\end{aligned}
			\label{eq. PDC reference-based LMMSE CE}
		\end{equation}
		and the closed-form solution of $\boldsymbol{\Gcal}_{k,c_j}\in\Cbb^{r_\Drm\times r_\Prm}$ is given by
		\begin{equation}
			\begin{aligned}
				\boldsymbol{\Gcal}_{k,c_j}
				=
				\Vb_c^{\Drm}
				\Sb_{k,c_j}^{\mathrm{res}}
				(\Vb^{\Prm})^{\Hf}
				\big(
					\Vb^{\Prm}
					\Tb_{k,c_j}^{\mathrm{res}}
					(\Vb^{\Prm})^{\Hf}
				\big)^{-1},
			\end{aligned}
			\label{eq. PDC reference-based LMMSE estimator}
		\end{equation}
		where $\Sb_{k,c_j}^{\mathrm{res}}\triangleq\Ebb[(\hb_{k,c_j} - \widehat{\hb}_{k,c_j}^{\mathrm{ref}})(\bar{\yb}_{k,c_j}^{\Wrm,\mathrm{res}})^{\Hf}]$ and $\Tb_{k,c_j}^{\mathrm{res}}\triangleq\Ebb[\bar{\yb}_{k,c_j}^{\Wrm,\mathrm{res}}(\bar{\yb}_{k,c_j}^{\Wrm,\mathrm{res}})^{\Hf}]$ are given by
		\begin{subequations}
			\begin{align}
				\Sb_{k,c_j}^{\mathrm{res}}
				&\triangleq
				\Sb_{k,c_j}
				-
				\varrho_{k,c_j}
				\Sb_{k,c_j}^{\mathrm{ref}}
				(\Tb_{k,c_j}^{\mathrm{ref}})^{-1}
				\Qb_{k,c_j}^{\Hf},
				\\
				\Tb_{k,c_j}^{\mathrm{res}}
				&\triangleq
				\Tb_{k,c_j}
				-
				\Qb_{k,c_j}
				(\Tb_{k,c_j}^{\mathrm{ref}})^{-1}
				\Qb_{k,c_j}^{\Hf}.
			\end{align}
			\label{eq. PDC reference-based ST}
		\end{subequations}

		Accordingly, the resulting channel estimate is given by
		\begin{equation}
			\begin{aligned}
				\widehat{\boldsymbol{\hcal}}_{k,c_j}^{\Drm}
				=
				\Vb_c^{\Drm}
				\widehat{\hb}_{k,c_j}^{\mathrm{ref}}
				+
				\boldsymbol{\Gcal}_{k,c_j}
				\Vb^{\Prm}
				\bar{\yb}_{k,c_j}^{\Wrm, \textrm{res}},
			\end{aligned}
			\label{eq. PDC conditional channel estimate}
		\end{equation}
		and stacking the estimated data-compressed channels of all users on subcarrier $c_j\in\Jcal_c$ yields
		\begin{equation}
			\begin{aligned}
				\widehat{\boldsymbol{\Hcal}}_{c_j}
				\triangleq
				\big[
					\widehat{\boldsymbol{\hcal}}_{1,c_j}^{\Drm},
					\ldots,
					\widehat{\boldsymbol{\hcal}}_{L,c_j}^{\Drm}
				\big].
			\end{aligned}
			\label{eq. PDC estimated compressed channel matrix}
		\end{equation}

		Furthermore, the estimation error of the data-compressed channel is defined as $\Delta\boldsymbol{\hcal}_{k,c_j}^{\Drm}\triangleq\boldsymbol{\hcal}_{k,c_j}^{\Drm}-\widehat{\boldsymbol{\hcal}}_{k,c_j}^{\Drm}$.
		Its covariance matrix $\boldsymbol{\Ccal}_{k,c_j}\triangleq\Ebb[\Delta\boldsymbol{\hcal}_{k,c_j}^{\Drm}(\Delta\boldsymbol{\hcal}_{k,c_j}^{\Drm})^{\Hf}]$ is given by
		\begin{equation}
			\begin{aligned}
				\boldsymbol{\Ccal}_{k,c_j}
				=
				\Vb_c^{\Drm}
				\Rb_{k,c_j}^{\mathrm{res}}
				(\Vb_c^{\Drm})^{\Hf}
				-
				\boldsymbol{\Scal}_{k,c_j}^{\mathrm{res}}
				(\boldsymbol{\Tcal}_{k,c_j}^{\mathrm{res}})^{-1}
				(\boldsymbol{\Scal}_{k,c_j}^{\mathrm{res}})^{\Hf},
			\end{aligned}
			\label{eq. PDC CE error covariance}
		\end{equation}
		where
		\begin{equation}
			\begin{aligned}
				\Rb_{k,c_j}^{\mathrm{res}}
				&=
				\Rb_{k,c_j}
				-
				\varrho_{k,c_j}^2
				\Sb_{k,c_j}^{\mathrm{ref}}
				(\Tb_{k,c_j}^{\mathrm{ref}})^{-1}
				(\Sb_{k,c_j}^{\mathrm{ref}})^{\Hf},
				\\
				\boldsymbol{\Scal}_{k,c_j}^{\mathrm{res}}
				&=
				\Vb_c^{\Drm}
				\Sb_{k,c_j}^{\mathrm{res}}
				(\Vb^{\Prm})^{\Hf},
				\\
				\boldsymbol{\Tcal}_{k,c_j}^{\mathrm{res}}
				&=
				\Vb^{\Prm}
				\Tb_{k,c_j}^{\mathrm{res}}
				(\Vb^{\Prm})^{\Hf}.
			\end{aligned}
			\label{eq. PDC compressed ST}
		\end{equation}

		\subsubsection{Compression-Based Data Equalization}

		For subcarrier $c_j\in\Jcal_c$, the compressed data signal is given by
		\begin{equation}
			\begin{aligned}
				\boldsymbol{\ycal}_{c_j}^{\Drm}
				&=
				\Vb_c^{\Drm}
				\yb_{c_j}^{\Drm}
				\\
				&=
				\widehat{\boldsymbol{\Hcal}}_{c_j}
				\xb_{c_j}^{\Drm}
				+
				\Delta\boldsymbol{\Hcal}_{c_j}
				\xb_{c_j}^{\Drm}
				+
				\boldsymbol{\ncal}_{c_j}^{\Drm},
			\end{aligned}
			\label{eq. PDC compressed data model}
		\end{equation}
		where $\Delta\boldsymbol{\Hcal}_{c_j}\triangleq\Vb_c^{\Drm}\Hb_{c_j}-\widehat{\boldsymbol{\Hcal}}_{c_j}$ denotes the channel estimation error matrix in the compressed domain, and $\boldsymbol{\ncal}_{c_j}^{\Drm}\triangleq\Vb_c^{\Drm}\nb_{c_j}^{\Drm}$ is the compressed noise.

		Given $\widehat{\boldsymbol{\Hcal}}_{c_j}$, the LMMSE equalizer $\Ub_{c_j}\in\Cbb^{L\times r_{\Drm}}$ for subcarrier $c_j\in\Jcal_c$ is obtained by solving
		\begin{equation}
			\begin{aligned}
				\min_{\Ub_{c_j}}
				\ &
				\Ebb
				\Big[
					\big\|
						\xb_{c_j}^{\Drm}
						-
						\Ub_{c_j}
						\boldsymbol{\ycal}_{c_j}^{\Drm}
					\big\|_2^2
					\mid
					\widehat{\boldsymbol{\Hcal}}_{c_j}
				\Big].
			\end{aligned}
			\label{eq. PDC LMMSE equalization problem}
		\end{equation}
		Accordingly, the equalizer is given by
		\begin{equation}
			\begin{aligned}
				\Ub_{c_j}
				=
				\widehat{\boldsymbol{\Hcal}}_{c_j}^{\Hf}
				\Big(
					\widehat{\boldsymbol{\Hcal}}_{c_j}
					\widehat{\boldsymbol{\Hcal}}_{c_j}^{\Hf}
					\!+\!
					\mathsmaller{\sum\limits_{\ell=1}^{L}}
					\boldsymbol{\Ccal}_{\ell,c_j}
					\!+\!
					\sigma_{c_j,\Drm}^{2}
					\Vb_c^{\Drm}
					(\Vb_c^{\Drm})^{\Hf}
				\Big)^{-1},
			\end{aligned}
			\label{eq. PDC LMMSE equalizer}
		\end{equation}
		and the estimated data signal is given by $\widehat{\xb}_{c_j}^{\Drm}=\Ub_{c_j}\boldsymbol{\ycal}_{c_j}^{\Drm}$.

	\subsection{Joint Pilot-and-Data Compression Design}
	\label{subsec:joint-pilot-data-compression}

	For given pilot and data compression matrices, substituting the LMMSE equalizer in \eqref{eq. PDC LMMSE equalizer} into \eqref{eq. PDC LMMSE equalization problem} gives the following MSE expression on subcarrier $c_j\in\Jcal_c$:
	\begin{equation}
		\begin{aligned}
			&
			\textrm{MSE}_{c_j}
			(\Vb^{\Prm},\Vb_c^{\Drm})
			\triangleq
			\tr\Big[
				\Ib_L
				-
				\widehat{\boldsymbol{\Hcal}}_{c_j}^{\Hf}
				\Big(
					\widehat{\boldsymbol{\Hcal}}_{c_j}
					\widehat{\boldsymbol{\Hcal}}_{c_j}^{\Hf}
					\\
					&
					\qquad\qquad\quad
					+
					\mathsmaller{\sum\limits_{\ell=1}^{L}}
					\boldsymbol{\Ccal}_{\ell,c_j}
					+
					\sigma_{c_j,\Drm}^{2}
					\Vb_c^{\Drm}
					(\Vb_c^{\Drm})^{\Hf}
				\Big)^{-1}
				\widehat{\boldsymbol{\Hcal}}_{c_j}
			\Big].
		\end{aligned}
		\label{eq. PDC MSE}
	\end{equation}

	However, the compression matrices must be designed before the current pilot observations become available.
	Hence, the instantaneous MSE cannot be evaluated during compression design, as $\widehat{\boldsymbol{\Hcal}}_{c_j}$ depends on the unavailable $\bar{\yb}_{k,c_j}^{\Wrm,\mathrm{res}}$.
	We thus take the expectation over the current pilot residuals conditioned on the available reference observations $\Ycal_{c_j}\triangleq\{\yb_{k,c_j}^{\Wrm,\mathrm{ref}}\}_{k=1}^{L}$.
	Specifically, we rewrite $\widehat{\boldsymbol{\Hcal}}_{c_j}$ and $\boldsymbol{\Ccal}_{\ell,c_j}$ as
	\begin{subequations}
		\begin{align}
			\widehat{\boldsymbol{\Hcal}}_{c_j}
			&=
			\Vb_c^{\Drm}
			\Phibd_{c_j},
			\label{eq. widehat Hcal_j}
			\\
			\boldsymbol{\Ccal}_{\ell,c_j}
			&=
			\Vb_c^{\Drm}
			\Psibd_{\ell,c_j}
			(\Vb_c^{\Drm})^{\Hf},
			\label{eq. Ccal_ellj}
		\end{align}
		\label{eq. PDC Hcal Ccal representations}%
	\end{subequations}
	where $\Phibd_{c_j}$ and $\Psibd_{\ell,c_j}$ are given by
	\begin{subequations}
		\begin{align}
			\Phibd_{c_j}
			&
			\!=
			\widehat{\Hb}_{c_j}^{\mathrm{ref}}
			\!+\!
			\mathsmaller{\sum\limits_{\ell=1}^{L}}
			\Sb_{\ell,c_j}^{\mathrm{res}}
			(\Vb^{\Prm})^{\Hf}
			(\boldsymbol{\Tcal}_{\ell,c_j}^{\mathrm{res}})^{-1}
			\Vb^{\Prm}
			\bar{\yb}_{\ell,c_j}^{\Wrm, \mathrm{res}}
			\eb_{\ell}^{\Tf},
			\label{eq. Phibd_cj}
			\\
			\Psibd_{\ell,c_j}
			&
			\!=
			\Rb_{\ell,c_j}^{\mathrm{res}}
			\!-
			\Sb_{\ell,c_j}^{\mathrm{res}}
			(\Vb^{\Prm})^{\Hf}
			(\boldsymbol{\Tcal}_{\ell,c_j}^{\mathrm{res}})^{-1}
			\Vb^{\Prm}
			(\Sb_{\ell,c_j}^{\mathrm{res}})^{\Hf},
			\label{eq. Psibd_ellc_j}
		\end{align}
		\label{eq. Phibd_ellj and Psibd_ellc_j}%
	\end{subequations}
	with $\widehat{\Hb}_{c_j}^{\mathrm{ref}}\triangleq[\widehat{\hb}_{1,c_j}^{\mathrm{ref}},\ldots,\widehat{\hb}_{L,c_j}^{\mathrm{ref}}]$ and $\eb_{\ell}\in\Cbb^{L}$ denoting the $\ell$-th canonical basis vector.

	Accordingly, substituting \eqref{eq. PDC Hcal Ccal representations} into \eqref{eq. PDC MSE} and taking the expectation yields
	\begin{subequations}
		\begin{align}
			&
			\Ebb\big[
			\textrm{MSE}_{c_j}
			(\Vb^{\Prm},\Vb_c^{\Drm})
			\mid\Ycal_{c_j}
		\big]
			\\
			= \, &
			\Ebb\bigg[
				\tr
				\Big[
					\Ib_L
					-
					\Phibd_{c_j}^{\Hf}
					(\Vb_c^{\Drm})^{\Hf}
					\Big(
						\Vb_c^{\Drm}
						\big(
							\Phibd_{c_j}
							\Phibd_{c_j}^{\Hf}
							+
							\Pibd_{c_j}
						\big)
						(\Vb_c^{\Drm})^{\Hf}
					\Big)^{-1}
					\notag
					\\
					&
					\qquad\qquad\qquad\qquad\qquad\qquad\quad
					\times
					\Vb_c^{\Drm}
					\Phibd_{c_j}
				\Big]
				\,\Big|\,
				\Ycal_{c_j}
			\bigg]
			\label{eq. PDC instantaneous structured MSE eq-2}
			\\
			= \, &
			\Ebb\Big[
				\tr
				\big[
					\big(
						\Ib_L
						+
						\Phibd_{c_j}^{\Hf}
						\bar{\Psibd}_{c_j}
						\Phibd_{c_j}
					\big)^{-1}
				\big]
				\mid
				\Ycal_{c_j}
			\Big],
			\label{eq. PDC instantaneous structured MSE eq-3}
		\end{align}
		\label{eq. PDC instantaneous structured MSE}%
	\end{subequations}
	where
	\begin{subequations}
		\begin{align}
			\Pibd_{c_j}
			& =
			\mathsmaller{\sum\limits_{\ell=1}^{L}}
			\Psibd_{\ell,c_j}
			+
			\sigma_{c_j,\Drm}^{2}
			\Ib_M,
			\\
			\bar{\Psibd}_{c_j}
			&=
			(\Vb_c^{\Drm})^{\Hf}
			\big(
				\Vb_c^{\Drm}
				\Pibd_{c_j}
				(\Vb_c^{\Drm})^{\Hf}
			\big)^{-1}
			\Vb_c^{\Drm},
		\end{align}
		\label{eq. bar Psibd_cj}%
	\end{subequations}
	and \eqref{eq. PDC instantaneous structured MSE eq-3} follows from the Woodbury identity. 

	\begin{lem}
		\label{lem: PDC full row rank}
		\rm
		For any $\Vb^{\Prm}$ and $\{\Vb_c^{\Drm}\}$, there exist full-row-rank compression matrices $\widetilde{\Vb}^{\Prm}$ and $\{\widetilde{\Vb}_c^{\Drm}\}$ such that
		\begin{equation}
			\begin{aligned}
				\Ebb\big[
					\textrm{MSE}_{c_j}
					(\widetilde{\Vb}^{\Prm},\!\widetilde{\Vb}_c^{\Drm})
					\!\mid\!
					\Ycal_{c_j}
				\big]
				\!\leq\!
				\Ebb\big[
					\textrm{MSE}_{c_j}
					(\Vb^{\Prm},\!\Vb_c^{\Drm})
					\!\mid\!
					\Ycal_{c_j}
				\big]
				, \, \forall c_j
			\end{aligned} \label{eq. full row rank MSE}
		\end{equation}
	\end{lem}
	
	\textit{Proof:} See Appendix~\ref{app: PDC full row rank}.
	
	By Lemma~\ref{lem: PDC full row rank}, it suffices to consider full-row-rank $\Vb^{\Prm}$ and $\{\Vb_c^{\Drm}\}$, for which the matrix inverses in \eqref{eq. Phibd_ellj and Psibd_ellc_j}--\eqref{eq. bar Psibd_cj} are well defined.
	We further construct a surrogate function as:
	\begin{equation}
		\begin{aligned}
			\Ebb
			\big[
				\textrm{MSE}_{c_j}
				(\Vb^{\Prm},\Vb_c^{\Drm})
				\mid
				\Ycal_{c_j}
			\big]
			\approx \ &
			\tr
			\big[
				\big(
					\Ib_L
					+
					\Mb_{c_j}
				\big)^{-1}
			\big]
			\\
			\triangleq \  &
			\overline{\textrm{MSE}}_{c_j}
			(\Vb^{\Prm},\Vb_c^{\Drm}),
		\end{aligned}
		\label{eq. PDC approximate MSE}
	\end{equation}
	where  
	\begin{subequations}
		\begin{align}
			\Mb_{c_j}
			\triangleq  \ &
			\Ebb
			\big[
				\Phibd_{c_j}^{\Hf}
				\bar{\Psibd}_{c_j}
				\Phibd_{c_j}
				\mid
				\Ycal_{c_j}
			\big] 
			\\
			= \ &
			(\widehat{\Hb}_{c_j}^{\mathrm{ref}})^{\Hf}
			\bar{\Psibd}_{c_j}
			\widehat{\Hb}_{c_j}^{\mathrm{ref}}
			+
			\mathsmaller{\sum\limits_{\ell=1}^{L}}
			\delta_{\ell,c_j}
			\eb_{\ell}
			\eb_{\ell}^{\Tf}
		\end{align} \label{eq. Mb_cj}%
	\end{subequations}
	with $\delta_{\ell,c_j} \triangleq \tr\big[ \bar{\Psibd}_{c_j} \big( \Rb_{\ell,c_j}^{\mathrm{res}} - \Psibd_{\ell,c_j} \big) \big]$.
	The detailed derivation of \eqref{eq. Mb_cj} is provided in Appendix \ref{appendix:Mb_cj}.

	\begin{prop}
		\label{prop: surrogate}
		\rm
		For arbitrary compression matrices $\Vb^\Prm$ and $\{\Vb_c^\Drm\}$, it holds that
		\begin{equation}
			\begin{aligned}
				0
				\leq
				\Ebb[\mathrm{MSE}_{c_j}\mid\Ycal_{c_j}]
				-
				\overline{\mathrm{MSE}}_{c_j}
				\leq
				\epsilon_{c_j},
			\end{aligned}
			\label{eq. surrogate approximation gap}
		\end{equation}
		where 
		\begin{equation}
			\begin{aligned}
				\epsilon_{c_j} 
				& \triangleq 
				\eta_{c_j} 
				\mathsmaller{\sum\limits_{\ell=1}^{L}}
				\tr(\Rb_{\ell,c_j}^{\mathrm{res}})
			\end{aligned} \label{eq. epsilon_cj}
		\end{equation}
		with $\eta_{c_j} = \sigma_{c_j,\Drm}^{-2} + \sigma_{c_j,\Drm}^{-4} \|\widehat{\Hb}_{c_j}^{\mathrm{ref}}\|_F^2$.
	\end{prop}

	\textit{Proof:} See Appendix~\ref{appendix:surrogate}.

	Proposition~\ref{prop: surrogate} shows that the gap between the expected MSE and the surrogate is bounded by $\epsilon_{c_j}$, which does not depend on $\mathbf{V}^{\mathrm{P}}$ or $\{\mathbf{V}_c^{\mathrm{D}}\}$. 
	In fact, in the RHS of \eqref{eq. epsilon_cj}, $\Rb_{\ell,c_j}^{\mathrm{res}}$ can be further decomposed as
	\begin{equation}
		\begin{aligned}
		\Rb_{\ell,c_j}^{\mathrm{res}}
		=
		(1-\varrho_{\ell,c_j}^{2})\Rb_{\ell,c_j}
		+
		\varrho_{\ell,c_j}^{2}\Cb_{\ell,c_j}^{\mathrm{ref}},
		\end{aligned} \label{eq. PDC R res decomposition}
	\end{equation}
	where $\Cb_{\ell,c_j}^{\mathrm{ref}} = \Rb_{\ell,c_j} - \Sb_{\ell,c_j}^{\mathrm{ref}} (\Tb_{\ell,c_j}^{\mathrm{ref}})^{-1} (\Sb_{\ell,c_j}^{\mathrm{ref}})^{\Hf}$ denotes the error covariance of the LMMSE estimate of $\hb_{\ell,c_j}^{\mathrm{ref}}$.
	The two terms in \eqref{eq. PDC R res decomposition} quantify the contributions of the temporal channel variation and the reference estimation error to the gap, respectively.
	The former decreases as $\varrho_{\ell,c_j} \rightarrow 1$, i.e., for low user mobility or recently acquired reference observations, while the latter decreases as the reference estimation becomes more accurate.
	Therefore, we formulate the joint pilot-and-data compression design problem by minimizing the surrogate:
	\begin{equation}
		\begin{aligned}
			\min_{\Vb^{\Prm},\{\Vb_c^{\Drm}\}}
			F\big(
				\Vb^{\Prm},
				\{\Vb_c^{\Drm}\}
			\big)
			\triangleq
			\mathsmaller{\sum\limits_{c=1}^{C}}
			\mathsmaller{\sum\limits_{j=1}^{|\Jcal_c|}}
			\overline{\textrm{MSE}}_{c_j}
			\big(
				\Vb^{\Prm},
				\Vb_c^{\Drm}
			\big).
		\end{aligned}
		\tag{P1}
		\label{eq. PDC structured compression design}
	\end{equation}

	\begin{rem}
		\rm
		\label{rem: reference acquisition cost}
		The reference-based design additionally requires forwarding full-dimensional reference pilot observations, whose overhead is nevertheless limited since they are updated only periodically, e.g., the SRS periodicity can be configured as 10 or 20 ms \cite{3gpp38211}.
		With an update period of $T_{\mathrm{ref}}$ coherence slots, forwarding the $N_\Prm$ full-dimensional reference pilot symbols incurs an amortized cost of $\textrm{FC}_{\mathrm{ref}}\triangleq N_{sc}MN_\Prm/T_{\mathrm{ref}}$ complex values per coherence slot, and hence the fronthaul cost of the reference-based PDC scheme is given by
		\begin{equation}
			\textrm{FC}_{\Prm\Drm\Crm}^{\mathrm{ref}}
			=
			\textrm{FC}_{\Prm\Drm\Crm}
			+
			\textrm{FC}_{\mathrm{ref}}.
			\label{eq. ref-PDC fronthaul cost}
		\end{equation}
		Taking the parameters in Section~\ref{sec: Compression Structure} and $T_{\mathrm{ref}}=10$, the fronthaul cost of the PDC scheme only increases from $28.75\%$ to $32.75\%$ of $\textrm{FC}_{\mathrm{conv}}$, which remains substantially lower than that of the DC scheme.

	\end{rem}

	Compared with the DC design problem, problem \eqref{eq. PDC structured compression design} is more challenging due to the nonlinear coupling between the pilot and data compression matrices.
	In the next section, we develop efficient algorithms to solve this problem.


\section{Proposed Algorithms}
In this section, we propose two algorithms to solve problem \eqref{eq. PDC structured compression design}.
By exploiting the structure of problem \eqref{eq. PDC structured compression design}, we reformulate it over Grassmann manifolds and develop an alternating optimization (AO)-based algorithm to solve it.
We also propose a low-complexity two-stage algorithm for practical implementation.

	\subsection{Grassmann-Manifold Reformulation}
	\label{subsec:grassmann-reformulation}

	The nonlinear matrix-fractional terms involved in problem \eqref{eq. PDC structured compression design} make the joint optimization of the pilot and data compression matrices challenging.
	Existing BCD- and ADMM-based methods for related compression design problems \cite{schizas2007distributed,zhang2019joint,xu2024joint} often rely on closed-form block updates, which can incur substantial computational costs in large-scale massive MIMO-OFDM systems.
	To address this issue, we develop a first-order alternating optimization framework that updates $\Vb^{\Prm}$ and $\{\Vb_c^{\Drm}\}$ alternately using gradient-based methods.

	Nevertheless, directly applying these first-order updates requires careful treatment of the matrix inverses embedded in the objective function and its gradients.
	Specifically, their dependence on the pilot and data compression matrices involves the following matrix-fractional mappings:
	\begin{subequations}
		\begin{align}
			\Kb_{\ell,c_j}^{\Prm}
			\big(
				\Vb^{\Prm}
			\big)
			&\triangleq
			(\Vb^{\Prm})^{\Hf}
			\big(
				\Vb^{\Prm}
				\Tb_{\ell,c_j}^{\mathrm{res}}
				(\Vb^{\Prm})^{\Hf}
			\big)^{-1}
			\Vb^{\Prm},
			\label{eq. pilot matrix fractional mapping}
			\\
			\Kb_{c_j}^{\Drm}
			\big(
				\Vb_c^{\Drm}
			\big)
			&\triangleq
			(\Vb_c^{\Drm})^{\Hf}
			\big(
				\Vb_c^{\Drm}
				\Pibd_{c_j}
				(\Vb_c^{\Drm})^{\Hf}
			\big)^{-1}
			\Vb_c^{\Drm},
			\label{eq. data matrix fractional mapping}
		\end{align}
		\label{eq. PDC matrix fractional mappings}%
	\end{subequations}
	where $\Pibd_{c_j}={\sum_{\ell=1}^{L}}\Psibd_{\ell,c_j}+\sigma_{c_j,\Drm}^{2}\Ib_M$.
	As the compression matrices are updated, the conditioning of the inverses in \eqref{eq. PDC matrix fractional mappings} directly affects the numerical stability of the objective and gradient evaluations.
	We therefore exploit the following structural property of problem \eqref{eq. PDC structured compression design}.
	\begin{prop}[Row-Space Invariance]
		\label{prop: PDC left invariance}
		\rm
		For arbitrary nonsingular matrices $\Lb^{\Prm}\in\Cbb^{r_{\Prm}\times r_{\Prm}}$ and $\Lb^{\Drm}\in\Cbb^{r_{\Drm}\times r_{\Drm}}$, it holds that
		\begin{equation}
			\begin{aligned}
				\overline{\textrm{MSE}}_{c_j}
				\big(
					\Vb^{\Prm},
					\Vb_c^{\Drm}
				\big)
				\!=
				\overline{\textrm{MSE}}_{c_j}
				\big(
					\Lb^{\Prm}\Vb^{\Prm},
					\Lb^{\Drm}\Vb_c^{\Drm}
				\big), \, \forall c_j\in\Jcal_c .
			\end{aligned}
			\label{eq. PDC left invariance}
		\end{equation}
	\end{prop}

	\textit{Proof:} See Appendix~\ref{app: PDC left invariance}.

	Proposition~\ref{prop: PDC left invariance} naturally implies that the objective function depends solely on the row spaces of the pilot and data compression matrices.
	Accordingly, the pilot and data compression subspaces can be regarded as points on the Grassmann manifolds $\operatorname{Gr}(r_{\Prm},M)$ and $\operatorname{Gr}(r_{\Drm},M)$, respectively, where $\operatorname{Gr}(r,M)\triangleq\{\Scal\subset\Cbb^{M}:\dim(\Scal)=r\}$ denotes the Grassmann manifold of $r$-dimensional subspaces of $\Cbb^{M}$.

	Therefore, without loss of generality, we can select the following row-orthonormal representations:
	\begin{subequations}
		\begin{align}
			\bar{\Vb}^{\Prm}
			&\triangleq
			\big(
				\Vb^{\Prm}
				(\Vb^{\Prm})^{\Hf}
			\big)^{-1/2}
			\Vb^{\Prm},
			\\
			\bar{\Vb}_c^{\Drm}
			&\triangleq
			\big(
				\Vb_c^{\Drm}
				(\Vb_c^{\Drm})^{\Hf}
			\big)^{-1/2}
			\Vb_c^{\Drm}.
		\end{align}
		\label{eq. PDC row orthonormal representations}%
	\end{subequations}
	
	By Proposition~\ref{prop: PDC left invariance}, these transformations leave the objective value unchanged, while the resulting matrices satisfy $\bar{\Vb}^{\Prm}(\bar{\Vb}^{\Prm})^{\Hf}=\Ib_{r_{\Prm}}$ and $\bar{\Vb}_c^{\Drm}(\bar{\Vb}_c^{\Drm})^{\Hf}=\Ib_{r_{\Drm}}$, respectively.
	More importantly, for any Hermitian positive-definite $\Ab\in\Cbb^{M\times M}$ and row-orthonormal $\Vb\in\Cbb^{r\times M}$, it holds that 
	\begin{equation}
		\begin{aligned}
			\lambda_{\min}(\Ab)\Ib_r
			\preceq
			\Vb\Ab\Vb^{\Hf}
			\preceq
			\lambda_{\max}(\Ab)\Ib_r,
		\end{aligned}
		\label{eq. compressed covariance eigenvalue bound}
	\end{equation}
	and hence the row-orthonormal representations do not introduce additional ill-conditioning into the matrix inverses in \eqref{eq. PDC matrix fractional mappings}.
	We therefore consider solving the following equivalent problem over the row-orthonormal representations.
	\begin{equation}
		\begin{aligned}
			\min_{\Vb^{\Prm},\{\Vb_c^{\Drm}\}}
			\quad &
			F\big(
				\Vb^{\Prm},
				\{\Vb_c^{\Drm}\}
			\big)
			\\
			\st\quad &
			\Vb^{\Prm}(\Vb^{\Prm})^{\Hf}
			=
			\Ib_{r_{\Prm}},
			\\
			&
			\Vb_c^{\Drm}(\Vb_c^{\Drm})^{\Hf}
			=
			\Ib_{r_{\Drm}}, \  \forall c.
		\end{aligned}
		\tag{P2}
		\label{eq. PDC Grassmann reformulation}
	\end{equation}

	\subsection{AO-Based Riemannian Gradient Descent}
	\label{subsec: AO-RGD}
	
	Since the objective function of problem \eqref{eq. PDC Grassmann reformulation} depends only on the row subspaces of the pilot and data compression matrices, we employ manifold optimization (MO) to solve it, which has been widely adopted for structured matrix designs in wireless communications \cite{yu2016alternating,cong2018hybrid,zhao2021partially}.
	Specifically, we combine the AO framework with Riemannian gradient descent (RGD) to alternately optimize the pilot and data compression matrices over their respective Grassmann manifolds.

	We first derive the Euclidean gradients of the objective function w.r.t. the pilot and data compression matrices. 
	Since each $\Vb_c^{\Drm}$ affects only the surrogate-MSE terms associated with the $c$-th cluster, while $\Vb^{\Prm}$ is shared across all clusters, the required Euclidean gradients can be written as
	\begin{subequations}
		\begin{align}
			\nabla_{\Vb_c^{\Drm}}F
			&=
			\mathsmaller{\sum\limits_{j=1}^{|\Jcal_c|}}
			\nabla_{\Vb_c^{\Drm}}
			\overline{\textrm{MSE}}_{c_j},
			\ \forall c,
			\label{eq. VD Euclidean gradient}
			\\
			\nabla_{\Vb^{\Prm}}F
			&=
			\mathsmaller{\sum\limits_{c=1}^{C}}
			\mathsmaller{\sum\limits_{j=1}^{|\Jcal_c|}}
			\nabla_{\Vb^{\Prm}}
			\overline{\textrm{MSE}}_{c_j},
			\label{eq. VP Euclidean gradient}
		\end{align}
		\label{eq. PDC Euclidean gradients}%
	\end{subequations}
	where the explicit expressions are derived in Appendix~\ref{app: Euclidean gradient derivation}.

	Following the standard Grassmann-manifold optimization \cite{absil2008optimization}, the corresponding Riemannian gradients are obtained by projecting the Euclidean gradients onto the tangent spaces of the respective Grassmann manifolds, i.e.,
	\begin{subequations}
		\begin{align}
			\operatorname{grad}_{\Vb_c^{\Drm}}\!F
			&=
			\nabla_{\Vb_c^{\Drm}}F
			\big(
				\Ib_M
				-
				(\Vb_c^{\Drm})^{\Hf}
				\Vb_c^{\Drm}
			\big),
			\ \forall c,
			\label{eq. VD Riemannian gradient}
			\\
			\operatorname{grad}_{\Vb^{\Prm}}\!F
			&=
			\nabla_{\Vb^{\Prm}}F
			\big(
				\Ib_M
				-
				(\Vb^{\Prm})^{\Hf}
				\Vb^{\Prm}
			\big).
			\label{eq. VP Riemannian gradient}
		\end{align}
		\label{eq. PDC Riemannian gradients}
	\end{subequations}

	The compression matrices are updated along the negative Riemannian-gradient directions, with the step sizes determined by the Armijo backtracking line search \cite{absil2008optimization}.
	A QR-based retraction is then applied after each accepted step to maintain row-orthonormal representatives of the updated subspaces.
	Specifically, the updates take the form
	\begin{subequations}
		\begin{align}
			\Vb_c^{\Drm,+}
			&=
			\operatorname{qf}\!
			\big[
				\big(
					\Vb_c^{\Drm}
					-
					\alpha_c^{\Drm}
					\operatorname{grad}_{\Vb_c^{\Drm}}\!F
				\big)^{\Hf}
			\big]^{\Hf},
			\ \forall c,
			\label{eq. VD RGD update}
			\\
			\Vb^{\Prm,+}
			&=
			\operatorname{qf}\!
			\big[
				\big(
					\Vb^{\Prm}
					-
					\alpha^{\Prm}
					\operatorname{grad}_{\Vb^{\Prm}}\!F
				\big)^{\Hf}
			\big]^{\Hf},
			\label{eq. VP RGD update}
		\end{align}
		\label{eq. PDC RGD updates}%
	\end{subequations}
	where $\operatorname{qf}(\cdot)$ denotes the Q-factor of the thin QR decomposition, and $\alpha_c^{\Drm}$ and $\alpha^{\Prm}$ denote the corresponding step sizes. 
	
	Combining the two RGD updates in \eqref{eq. PDC RGD updates}, each AO iteration consists of updating $\{\Vb_c^{\Drm}\}_{c=1}^{C}$ with $\Vb^{\Prm}$ fixed, followed by the update of $\Vb^{\Prm}$ using the latest data compression matrices. 
	The overall procedure is summarized in Algorithm~\ref{alg: AO-RGD}.
	Since $F$ is smooth and bounded below on the compact feasible set of \eqref{eq. PDC Grassmann reformulation}, the Armijo step sizes in \eqref{eq. VD RGD update} and \eqref{eq. VP RGD update} are bounded away from zero, and each block update decreases $F$ by at least a constant multiple of the squared norm of the corresponding gradient \cite{boumal2019global}.
	Hence, the objective values of AO-RGD are nonincreasing and convergent, and every accumulation point of the iterates is a critical point of \eqref{eq. PDC Grassmann reformulation}.

	\begin{algorithm}[t]
		\caption{Proposed AO-RGD Algorithm}
		\label{alg: AO-RGD}
		\begin{algorithmic}[1]
			\STATE Initialize row-orthonormal $\Vb^{\Prm}$ and $\{\Vb_c^{\Drm}\}_{c=1}^{C}$.
			\REPEAT
			\FOR{$c=1,\ldots,C$}
			\STATE Compute $\nabla_{\Vb_c^{\Drm}}F$ via \eqref{eq. VD Euclidean gradient}.
			\STATE Update $\Vb_c^{\Drm}$ according to \eqref{eq. VD Riemannian gradient} and \eqref{eq. VD RGD update}.
			\ENDFOR
			\STATE Compute $\nabla_{\Vb^{\Prm}}F$ via \eqref{eq. VP Euclidean gradient}.
			\STATE Update $\Vb^{\Prm}$ according to \eqref{eq. VP Riemannian gradient} and \eqref{eq. VP RGD update}.
			\UNTIL{the stopping criterion is satisfied}
		\end{algorithmic}
	\end{algorithm}

	\subsection{Low-Complexity Two-Stage Algorithm}
	\label{subsec:low-complexity}

	Although the AO-RGD algorithm developed above relies on first-order updates, it still jointly optimizes $\Vb^{\Prm}$ and $\{\Vb_c^{\Drm}\}$ through alternating updates.
	Once $\Vb^{\Prm}$ is fixed, however, the objective decomposes into $C$ independent cluster-wise subproblems, where each $\Vb_c^{\Drm}$ can be optimized individually. 
	This motivates a two-stage design that separately determines the pilot and data compression matrices, thereby avoiding the alternating updates in the AO-RGD algorithm.

	We first consider a non-iterative design of the pilot compression matrix $\Vb^{\Prm}$.
	Recall that $\Vb^{\Prm}$ is shared across all subcarriers and is applied to the separated pilot observations $\{\yb_{k,c_j}^{\Wrm}\}$.
	Therefore, we seek an $r_{\Prm}$-dimensional subspace that best preserves the energy of these observations.
	Specifically, $\Vb^{\Prm}$ is designed by solving
	\begin{equation}
		\begin{aligned}
			\min_{\Vb^{\Prm}}
			\ &
			\mathsmaller{\sum\limits_{c=1}^{C}}
			\mathsmaller{\sum\limits_{j=1}^{|\Jcal_c|}}
			\mathsmaller{\sum\limits_{k=1}^{L}}
			\Ebb
			\Big[
				\big\|
					\yb_{k,c_j}^{\Wrm}
					-
					(\Vb^{\Prm})^\Hf
					\Vb^{\Prm}
					\yb_{k,c_j}^{\Wrm}
				\big\|_2^2
			\Big],
			\\
			\st\  &
			\Vb^{\Prm}(\Vb^{\Prm})^{\Hf}
			=
			\Ib_{r_{\Prm}}.
		\end{aligned}
		\label{eq. PCA pilot problem}
	\end{equation}

	Using $\Ebb\big[\yb_{k,c_j}^{\Wrm}(\yb_{k,c_j}^{\Wrm})^\Hf\big]=\Tb_{k,c_j}$, problem \eqref{eq. PCA pilot problem} can be equivalently written as
	\begin{equation}
		\begin{aligned}
			\max_{\Vb^{\Prm}}
			\ &
			\tr
			\big[
				\Vb^{\Prm}
				\Upsilonbd
				(\Vb^{\Prm})^\Hf
			\big],
			\\
			\st\  &
			\Vb^{\Prm}(\Vb^{\Prm})^{\Hf}
			=
			\Ib_{r_{\Prm}}.
		\end{aligned}
		\label{eq. PCA pilot problem equivalent}
		\tag{P3}
	\end{equation}
	where $\Upsilonbd\triangleq\sum_{c=1}^{C}\sum_{j=1}^{|\Jcal_c|}\sum_{k=1}^{L}\Tb_{k,c_j}$.
	Problem \eqref{eq. PCA pilot problem equivalent} is a classical principal component analysis (PCA) problem.
	Hence, the rows of $\Vb^{\Prm}$ are given by the Hermitian transposes of the $r_{\Prm}$ dominant eigenvectors of $\Upsilonbd$.

	With $\Vb^{\Prm}$ fixed at the PCA solution, the remaining optimization in \eqref{eq. PDC Grassmann reformulation} decomposes into $C$ independent cluster-wise data compression subproblems.
	For the $c$-th cluster, the resulting subproblem is
	\begin{equation}
		\begin{aligned}
			\min_{\Vb_c^{\Drm}}
			\quad &
			\mathsmaller{\sum\limits_{j=1}^{|\Jcal_c|}}
			\,
			\overline{\textrm{MSE}}_{c_j}
			\big(
				\Vb^{\Prm},
				\Vb_c^{\Drm}
			\big)
			\\
			\st\quad &
			\Vb_c^{\Drm}
			(\Vb_c^{\Drm})^\Hf
			=
			\Ib_{r_{\Drm}}.
		\end{aligned}
		\tag{P4}
		\label{eq. V subproblem PCA-RGD}
	\end{equation}
	Problem \eqref{eq. V subproblem PCA-RGD} is exactly the data compression subproblem considered in the AO-RGD algorithm with $\Vb^{\Prm}$ fixed, and can therefore be efficiently solved using the RGD procedure developed above.
	The resulting two-stage procedure is referred to as the PCA-RGD algorithm.

	\subsection{Computational Complexity}
	\label{subsec: computational complexity}

	\begin{table}[t]
		\centering
		\caption{Computational Complexities of the Proposed Algorithms}
		\label{tab: computational complexity}
		\renewcommand{\arraystretch}{1.15}
		\setlength{\tabcolsep}{5pt}
		\begin{tabular}{c|c}
			\hline
			Operation
			&
			Computational complexity
			\\
			\hline
			$\nabla_{\Vb_c^{\Drm}}F$
			&
			$\mathcal{O}\!\left(N_{sc}M^2 (r_{\Drm}+L)\right)$
			\\
			$\nabla_{\Vb^{\Prm}}F$
			&
			$\mathcal{O}\!\left(LN_{sc}M^2(r_{\Prm}+r_{\Drm})\right)$
			\\
			PCA
			&
			$\mathcal{O}\!\left(LN_{sc}M^2+M^3\right)$
			\\
			\hline
		\end{tabular}
	\end{table}

	We briefly analyze the computational complexities of the proposed algorithms, where only the dominant-order terms under $r_{\Prm},r_{\Drm}\ll M$ are considered.
	The computational complexities of the key operations involved in these algorithms are summarized in Table~\ref{tab: computational complexity}.
	For AO-RGD, the data-compressor gradient in \eqref{eq. app VD gradient} is evaluated for all subcarriers, while the common pilot-compressor gradient in \eqref{eq. app VP gradient} further involves all $L$ users.
	Hence, the pilot-compressor update generally incurs a higher computational cost, and both gradient evaluations are repeatedly performed during the AO iterations.
	For PCA-RGD, the PCA-based pilot design requires constructing $\Upsilonbd$ and performing a single $M$-dimensional EVD.


\section{Simulation Results}
\label{sec: simulation}

In this section, we evaluate the performance of the proposed PDC scheme and algorithms.
We consider a system with $M=128$ BS antennas, $L=32$ single-antenna users, and $N_{sc}=128$ subcarriers.
The numbers of pilot and data symbols within a coherence slot are $N_\Prm=8$ and $N_\Drm=12$, respectively.
Each pilot symbol is shared by 4 users, whose cyclic shifts are uniformly assigned such that their delay-domain channel supports start $N_{sc}/4$ samples apart.
The carrier frequency and subcarrier spacing are set to $4.9$ GHz and $15$ kHz, respectively.
The user velocity is set to $v_k=1$ m/s, $\forall k$.
In the simulations, the fronthaul costs are normalized by $\textrm{FC}_{\mathrm{conv}}$ with $T_{\mathrm{ref}}=10$, and different fronthaul costs are obtained by varying $r_\Prm$ and $r_\Drm$.
The SNR is defined as $\mathrm{SNR}=10\log_{10}(E_s/N_0)$ and is varied through $E_s$, where $E_s$ is the transmit-symbol power and $N_0$ is the noise power, and the user data symbols are drawn from the QPSK constellation.
The RGD iterations terminate when the relative change in the objective value between two successive iterations falls below $10^{-5}$.

We follow the Gaussian local-scattering model \cite[Eq.~(2.23)]{bjornson2017massive} to construct the spatial covariance of each tap and adopt a spatially correlated tapped-delay-line (TDL) channel.
The channel tap is generated as $\widetilde{\hb}_{\ell,\tau}\sim\Ccal\Ncal(\zerobf,\widetilde{\Rb}_{\ell,\tau})$, where $\widetilde{\Rb}_{\ell,\tau}$ is given by
\begin{equation}
	\begin{aligned}
		\big[\widetilde{\Rb}_{\ell,\tau}\big]_{m,n}
		=
		p_{\ell,\tau}
		\int
		e^{\mathrm{i}2\pi d_H(m-n)\sin\bar{\varphi}}
		f_{\ell,\tau}(\bar{\varphi})
		\,\drm\bar{\varphi}.
	\end{aligned}\label{eq. spatial covariance}
\end{equation}
Here, $d_H=0.5$ is the antenna spacing normalized by the carrier wavelength, and $f_{\ell,\tau}(\bar{\varphi})$ is the probability density of the arrival angle $\bar{\varphi}=\varphi_{\ell,\tau}+\delta$.
The nominal tap angle is denoted by $\varphi_{\ell,\tau}$ and $\delta\sim\mathcal N(0,\sigma_\varphi^2)$ models local scattering with $\sigma_\varphi=5^\circ$.
User directions are uniformly drawn from a $120^\circ$ sector, and the nominal tap angles are uniformly offset within $\pm2^\circ$ of the corresponding user directions; these angles remain fixed across trials.
The tap powers follow the normalized exponential decay profile $p_{\ell,\tau}=e^{-\tau/\rho_{\ell}}/\sum_{t=0}^{T_{\ell}-1}e^{-t/\rho_{\ell}}$, where $T_{\ell}=N_{sc}/4$ is the number of taps and $\rho_{\ell}=2$ controls the power decay.
We also evaluate the proposed schemes using the ``3GPP\_38.901\_UMa\_NLOS'' channel model generated using the QuaDRiGa channel simulator \cite{jaeckel2014quadriga}, which provides a more realistic propagation environment.
The channel covariance matrices are obtained as sample covariances averaged over $200$ independent channel realizations.

	\subsection{Delay-Domain Effect of the Pilot Compression Structure}
	\label{sec. Delay-Domain Effect of the Pilot Compression Structure}

	\begin{figure}[t]
		\centering
		\subfloat
		{\includegraphics[width=0.48\linewidth]{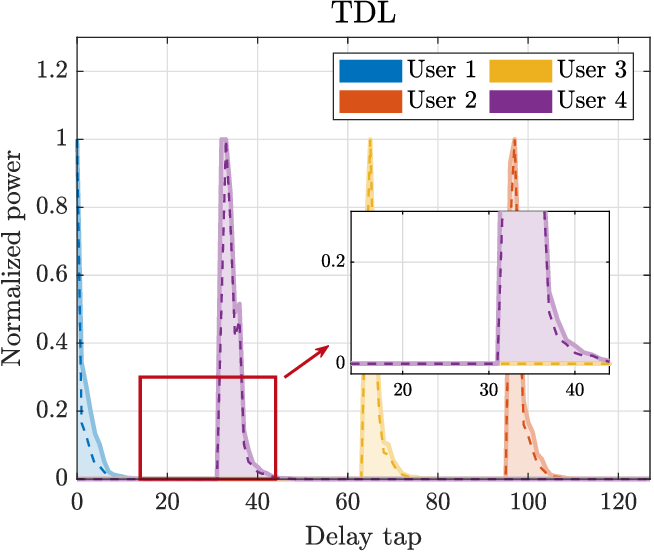}}
		\hspace{0.01cm}
		\subfloat
		{\includegraphics[width=0.48\linewidth]{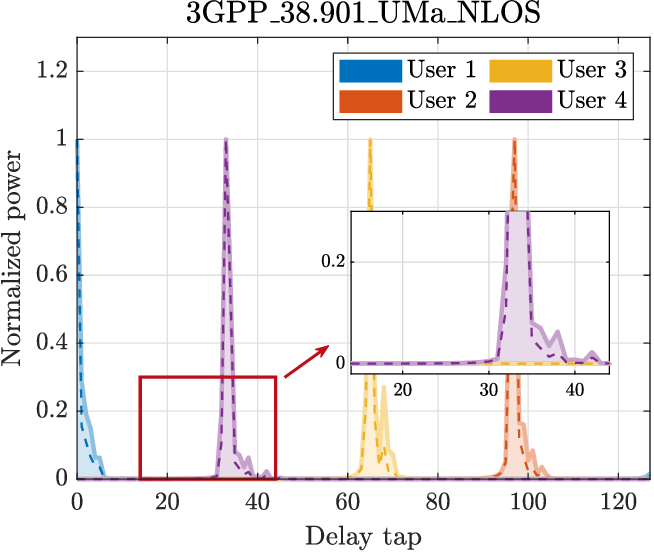}}
		\caption{Delay-spread effect on the unclustered pilot compression with $C=8$, $r_\Prm=32$, $r_\Drm=32$, $\Delta t=5$ms and $\mathrm{SNR}=0$ dB.}
		\label{fig. Delay-spread effect on the unclustered pilot compression}
	\end{figure}
	\begin{figure}[t]
		\centering
		\subfloat
		{\includegraphics[width=0.48\linewidth]{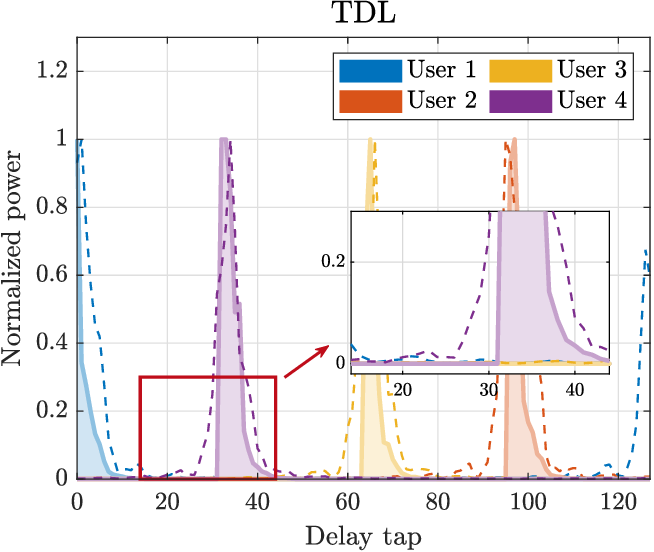}}
		\hspace{0.01cm}
		\subfloat
		{\includegraphics[width=0.48\linewidth]{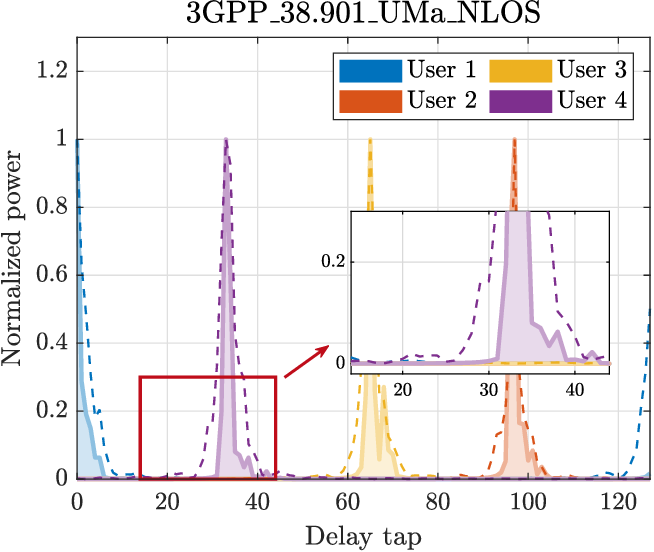}}
		\caption{Delay-spread effect on the clustered pilot compression with $C=8$, $r_\Prm=32$, $r_\Drm=32$, $\Delta t=5$ms and $\mathrm{SNR}=0$ dB.}
		\label{fig. Delay-spread effect on the clustered pilot compression}
	\end{figure}
	\begin{figure}[t]
		\centering
		\subfloat
		{\includegraphics[width=0.48\linewidth]{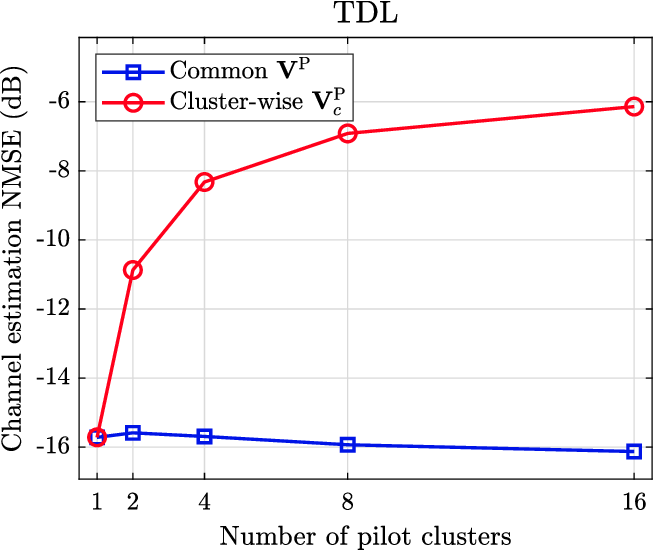}}
		\hspace{0.01cm}
		\subfloat
		{\includegraphics[width=0.48\linewidth]{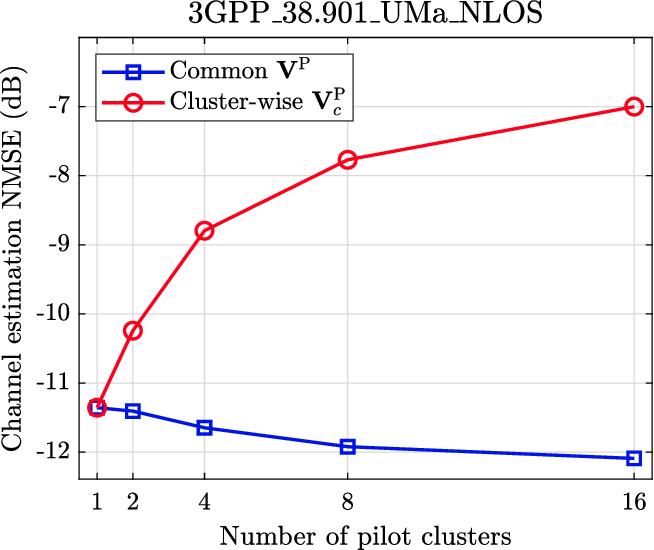}}
		\caption{Channel NMSE v.s. number of pilot-compression clusters with $r_\Prm=32$, $r_\Drm=32$, $\Delta t=5$ms and $\mathrm{SNR}=0$ dB.}
		\label{fig. Channel NMSE v.s. VP number}
	\end{figure}

	Before evaluating the performance of the proposed PDC schemes, we first illustrate the delay-domain effect of the pilot-compression structure characterized in Proposition~\ref{prop: Delay-Spread Property}.
	In Fig.~\ref{fig. Delay-spread effect on the unclustered pilot compression}, the subcarriers are partitioned into $C=8$ clusters for data compression, while a single pilot compression matrix is designed using all subcarriers according to AO-RGD and is applied uniformly over the entire bandwidth.
	For comparison, Fig.~\ref{fig. Delay-spread effect on the clustered pilot compression} adopts the same $C=8$ subcarrier partition, where an individual pilot compression matrix is designed for each cluster and is obtained following a similar alternating gradient-based procedure.
	It can be observed that the common pilot compressor preserves the original delay-domain supports, whereas the cluster-dependent design introduces additional components outside these supports, leading to an enlarged delay spread.
	This corroborates Proposition~\ref{prop: Delay-Spread Property}.

	Fig.~\ref{fig. Channel NMSE v.s. VP number} further quantifies this effect through the NMSE of compressed channel estimation at $\textrm{SNR}=0$ dB, with the number of pilot-compression clusters ranging from $1$ to $16$.
	With the common compressor, the NMSE remains relatively stable as the number of clusters increases.
	In contrast, the cluster-wise compressors degrade monotonically, from $-11.4$ to $-7.0$ dB for the ``3GPP\_38.901\_UMa\_NLOS'' channel and from $-15.7$ to $-6.1$ dB for the TDL channel as $C$ grows to $16$.
	Since the estimator in \eqref{eq. PDC conditional channel estimate} presumes perfect pilot separation, the out-of-support energy in Fig.~\ref{fig. Delay-spread effect on the clustered pilot compression} acts as unmodeled interference, which grows with the frequency variation among the cluster-wise compressors.
	\FloatBarrier

	\subsection{Performance Analysis of the Proposed PDC Schemes}
	\label{sec. Performance Analysis of the Proposed PDC Schemes}
	\begin{figure}[t]
		\centering
		\subfloat
		{\includegraphics[width=0.48\linewidth]{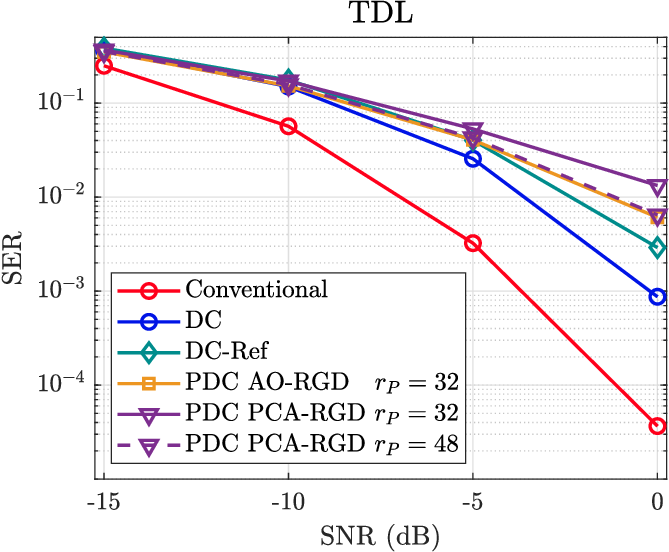}}
		\hspace{0.01cm}
		\subfloat
		{\includegraphics[width=0.48\linewidth]{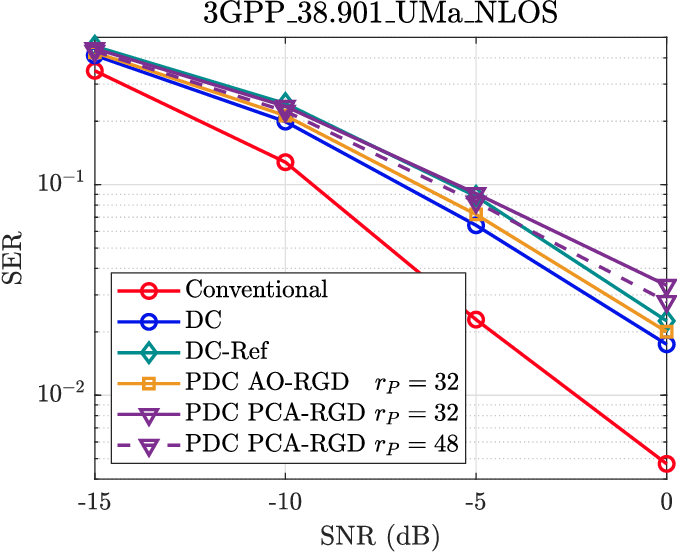}}
		\caption{SER comparison of proposed algorithms with $C=2$, $r_\Drm=32$ and $\Delta t=5$ms.}
		\label{fig. Overall SER comparison}
	\end{figure}
	\begin{figure}[t]
		\centering
		\subfloat
		{\includegraphics[width=0.48\linewidth]{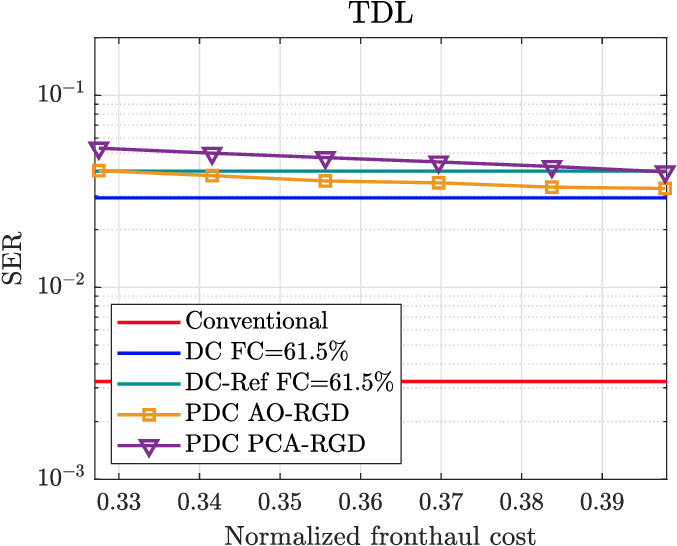}}
		\hspace{0.01cm}
		\subfloat
		{\includegraphics[width=0.48\linewidth]{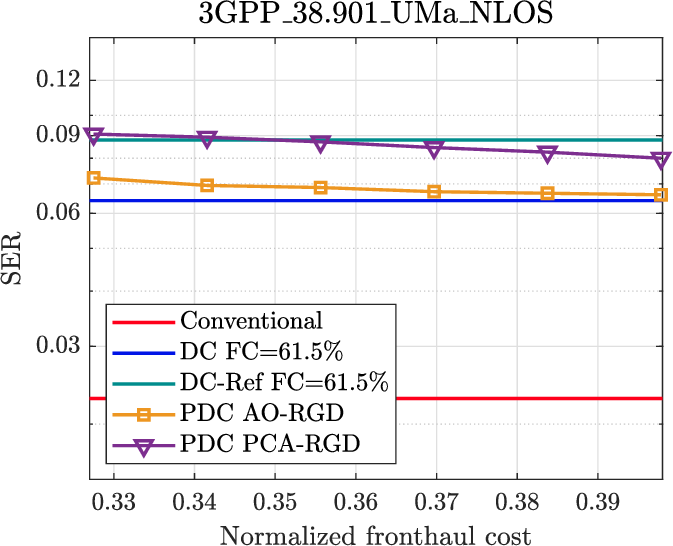}}
		\caption{SER of proposed algorithms under different normalized fronthaul costs with $C=2$, $r_\Drm=32$, $\Delta t=5$ms and $\textrm{SNR}=-5$ dB.}
		\label{fig. SER vs Fronthaul comparison with fixed-rD}
	\end{figure}
	\begin{figure}[t]
		\centering
		\subfloat
		{\includegraphics[width=0.48\linewidth]{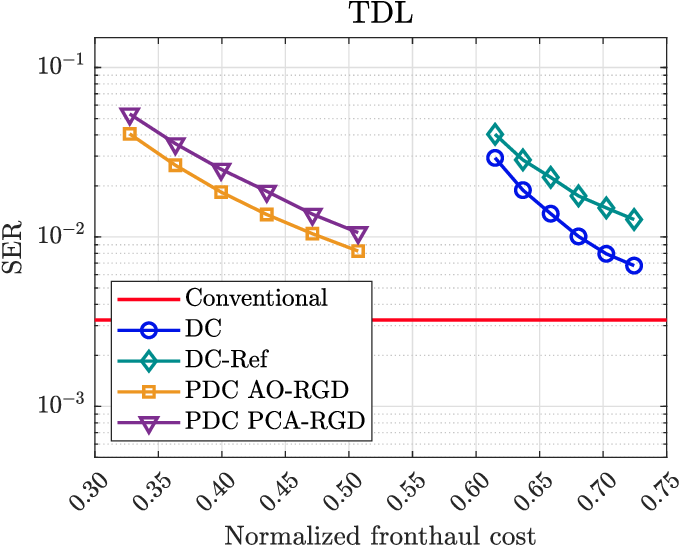}}
		\hspace{0.01cm}
		\subfloat
		{\includegraphics[width=0.48\linewidth]{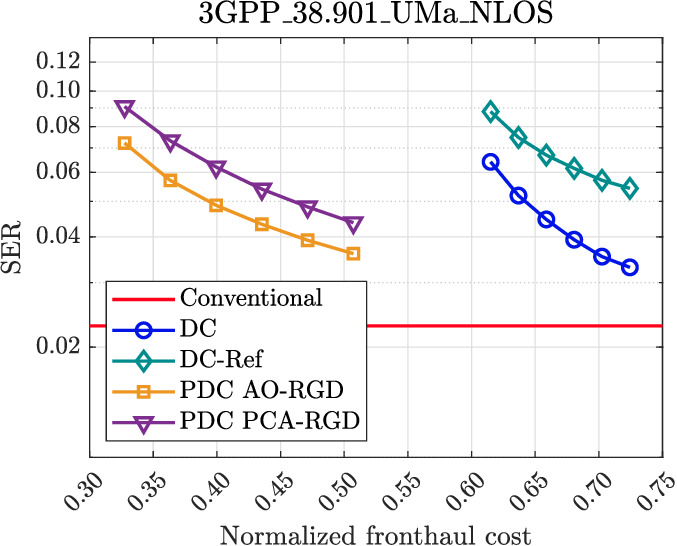}}
		\caption{SER of proposed algorithms under different normalized fronthaul costs with $C=2$, $r_\Drm=r_\Prm$, $\Delta t=5$ms and $\textrm{SNR}=-5$ dB.}
		\label{fig. SER vs Fronthaul comparison with flexed-rD}
	\end{figure}
		\begin{figure}[t]
		\centering
		\subfloat
		{\includegraphics[width=0.48\linewidth]{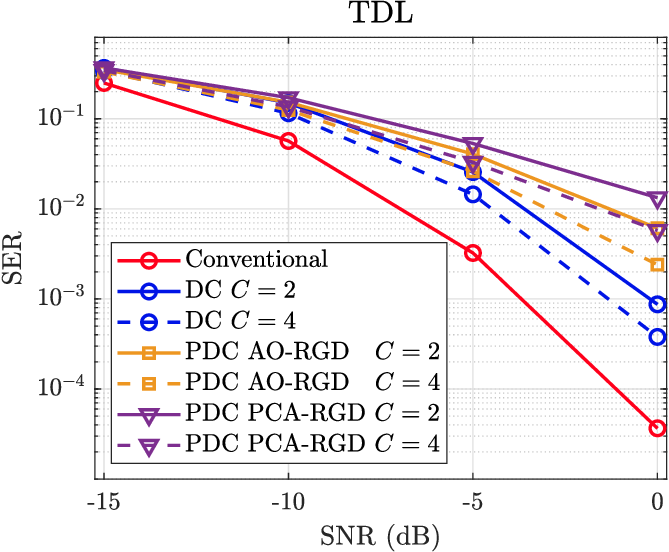}}
		\hspace{0.01cm}
		\subfloat
		{\includegraphics[width=0.48\linewidth]{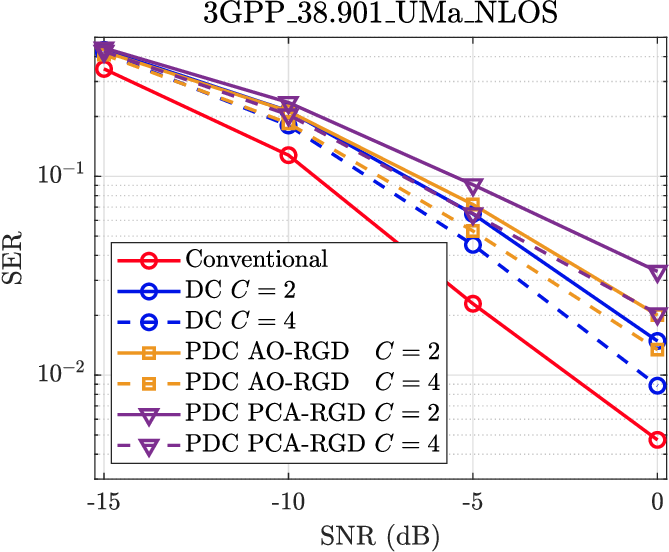}}
		\caption{SER of proposed algorithms under different numbers of data-compression clusters $C$ with $r_\Drm=32$, $r_\Prm=32$ and $\Delta t=5$ms.}
		\label{fig. SER vs SNR comparison with VD clusters}
	\end{figure}
	\begin{figure}[t]
		\centering
		\subfloat
		{\includegraphics[width=0.48\linewidth]{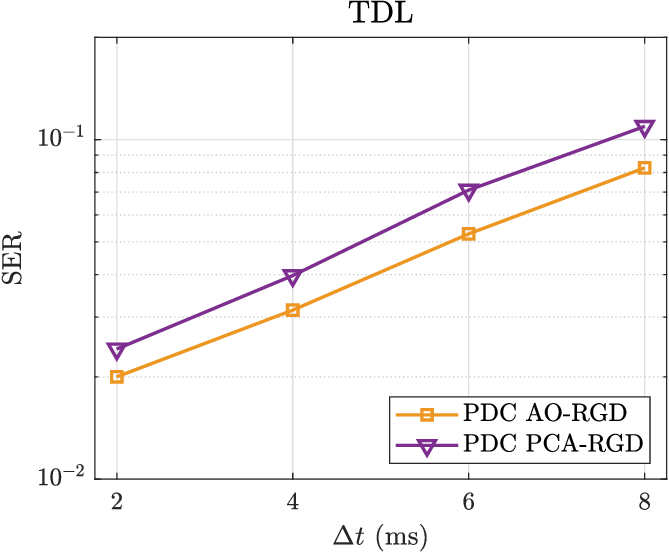}}
		\hspace{0.01cm}
		\subfloat
		{\includegraphics[width=0.48\linewidth]{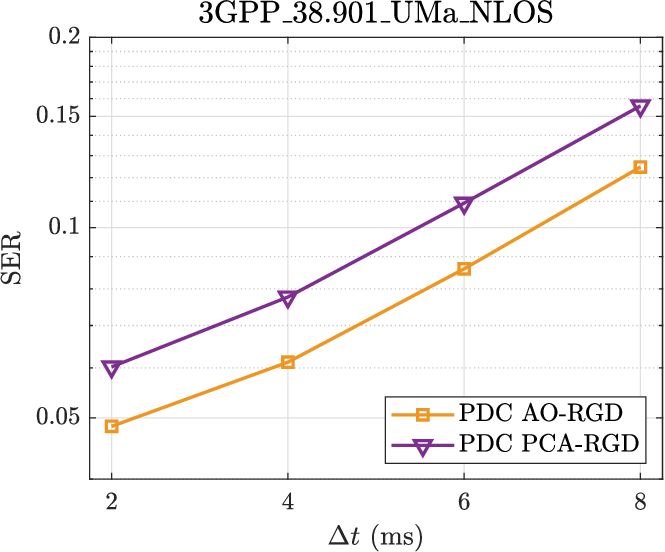}}
		\caption{Temporal SER comparison for the proposed algorithms with $C=2$, $r_\Drm=32$, $r_\Prm=32$ and $\textrm{SNR}=-5$ dB.}
		\label{fig. Temporal SER comparison}
	\end{figure}
		\begin{figure}[t]
		\centering
		\subfloat
		{\includegraphics[width=0.48\linewidth]{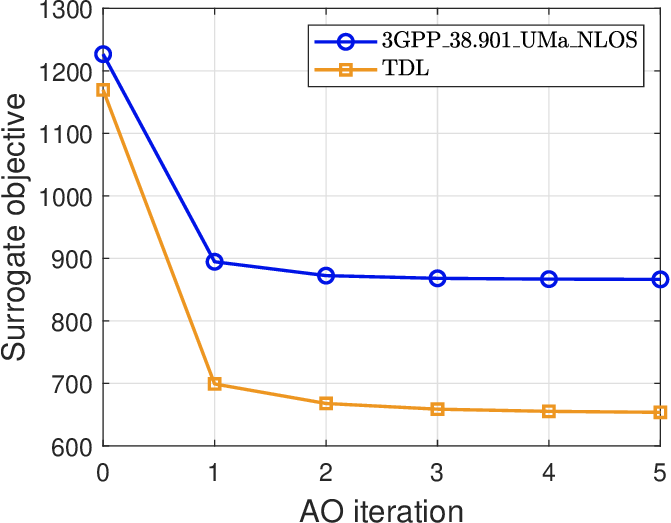}}
		\hspace{0.01cm}
		\subfloat
		{\includegraphics[width=0.48\linewidth]{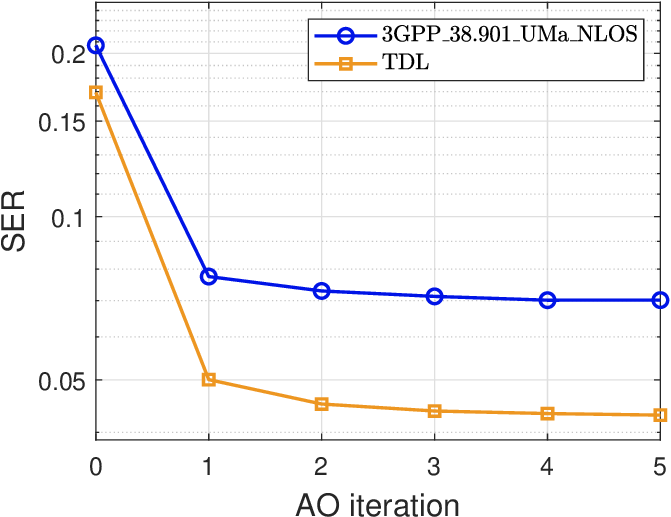}}
		\caption{Surrogate objective and actual SER v.s. the number of iterations for AO-RGD with $C=2$, $r_\Drm=32$, $r_\Prm=32$, $\Delta t=5$ms and $\textrm{SNR}=-5$ dB.}
		\label{fig. Convergence of AO-RGD}
	\end{figure}

	Fig.~\ref{fig. Overall SER comparison} compares the symbol error rate (SER) performance of the proposed PDC schemes at different transmission SNRs.
	The SER is defined as the ratio of the number of incorrectly detected symbols to the total number of transmitted symbols, which is averaged over $30$ independent Monte Carlo trials.
	The conventional full-dimensional LMMSE receiver and two DC schemes are included as benchmarks, both of which forward the current pilot observations in full dimension.
	The first, referred to as the DC scheme, adopts the reference-based design in \eqref{eq. PDC structured compression design} with $\Vb^{\Prm}=\Ib_M$, i.e., without pilot compression, and thus can be regarded as a performance upper bound of the PDC scheme.
	The second, referred to as the DC-ref scheme, follows \cite{xu2024joint} and designs $\{\Vb_c^{\Drm}\}$ by treating the reference-based channel estimate as the current channel.
	Across both channel models, the AO-RGD-based PDC scheme achieves SER performance close to that of the DC scheme, indicating that the compressed pilot observations are sufficient to approach the performance attainable without pilot compression.
	In contrast, the DC-ref scheme exhibits a noticeable degradation relative to the DC scheme, since it disregards the channel aging between the reference and current slots.
	This confirms that accounting for the temporal channel evolution is essential for reference-based compression design.
	The low-complexity PCA-RGD algorithm exhibits higher SER than AO-RGD due to its simplified two-stage design, where the pilot and data compression matrices are no longer jointly optimized.
	Nevertheless, increasing the pilot compression dimension from $r_{\Prm}=32$ to $r_{\Prm}=48$ narrows its performance gaps to AO-RGD.

	To validate the advantage of the proposed PDC scheme in terms of fronthaul cost reduction, we evaluate the SER of the proposed schemes under different fronthaul costs.
	Since the DC and DC-ref schemes also require the reference observations, their fronthaul costs are calculated as $\textrm{FC}_{\Drm\Crm}^{\mathrm{ref}}=\textrm{FC}_{\Drm\Crm}+\textrm{FC}_{\mathrm{ref}}$, while that of the PDC scheme is given by \eqref{eq. ref-PDC fronthaul cost}.
	In Fig.~\ref{fig. SER vs Fronthaul comparison with fixed-rD}, we fix $r_{\Drm}=32$ and vary $r_{\Prm}=32:4:52$ to analyze its impact.
	One can observe that increasing $r_{\Prm}$ provides only marginal improvement for the PDC scheme, since the equalization MSE depends on the channel estimate only through its projection $\Vb_c^{\Drm}\Phibd_{c_j}$, and the additional pilot dimensions mainly capture channel components that are subsequently discarded by data compression.
	Fig.~\ref{fig. SER vs Fronthaul comparison with flexed-rD} further considers $r_{\Prm}=r_{\Drm}=32:4:52$, where increasing both $r_{\Prm}$ and $r_{\Drm}$ leads to improved SER performance for all schemes.
	It shows that the SER of both the PDC and DC schemes approaches that of the conventional scheme as the fronthaul cost increases, whereas the PDC scheme requires considerably less fronthaul resource.
	At a fronthaul cost of $51\%$, the AO-RGD scheme attains an SER of $0.036$ under the ``3GPP\_38.901\_UMa\_NLOS'' channel and $0.008$ under the TDL channel, whereas the DC scheme attains the same SERs at a fronthaul cost of $70\%$.

	We next investigate the impact of the number of data-compression clusters.
	Fig.~\ref{fig. SER vs SNR comparison with VD clusters} compares the SER performance with $C=2$ and $C=4$.
	It shows that increasing $C$ improves the SER performance, since each data compression matrix $\Vb_c^{\Drm}$ is shared by fewer subcarriers and can better adapt to the frequency-selective channel variations.
	Meanwhile, the additional fronthaul overhead remains moderate: with $r_{\Prm}=r_{\Drm}=32$, increasing $C$ from $2$ to $4$ raises the fronthaul cost of the PDC scheme only from $32.75\%$ to $35.25\%$.

	Fig.~\ref{fig. Temporal SER comparison} evaluates the sensitivity of the proposed reference-based design to the temporal correlation between the reference and current channels, where $\Delta t$ ranges from $2$ to $8$ ms, corresponding to $\varrho_{\ell,c_j}$ decreasing from $0.99$ to $0.84$.
	As $\Delta t$ increases, the SER of both algorithms rises steadily, e.g., from $4.8\%$ to $12.5\%$ under the ``3GPP\_38.901\_UMa\_NLOS'' channel and from $2.0\%$ to $8.3\%$ under the TDL channel for AO-RGD.
	This degradation follows from \eqref{eq. PDC R res decomposition}, where a smaller $\varrho_{\ell,c_j}$ shifts the weight of $\Rb_{\ell,c_j}^{\mathrm{res}}$ from the reference estimation error $\Cb_{\ell,c_j}^{\mathrm{ref}}$ toward the full channel covariance $\Rb_{\ell,c_j}$, which enlarges the gap bound $\epsilon_{c_j}$ in \eqref{eq. epsilon_cj} and the residual uncertainty that must be resolved by the compressed current pilots.

	Fig.~\ref{fig. Convergence of AO-RGD} shows that the surrogate objective of AO-RGD saturates within a few AO iterations, and the resulting SER follows the same trend, indicating that minimizing the surrogate effectively improves the equalization performance.


\section{Conclusion}

In this paper, we have investigated the joint channel estimation and data equalization problem for UL massive MIMO-OFDM systems under limited fronthaul capacity.
To reduce the fronthaul cost, we have developed a pilot-and-data compression scheme, where both the received pilot and data signals are compressed at the RRU before being forwarded to the BBU.
By analyzing the delay-domain effect of pilot compression, we have shown that cluster-dependent pilot compression may enlarge the channel delay spread, which motivates a heterogeneous compression structure with a common pilot compressor shared across all subcarriers and cluster-wise data compressors.
To support data equalization under this architecture, we have developed a reference-based channel estimation framework that exploits previously acquired reference observations and current compressed pilot signals.
A statistical surrogate is constructed, which allows us to design compression matrices via solving the joint pilot-and-data compression design problem.
By exploiting the row-space invariance of the formulated problem, we have reformulated the joint compression design over Grassmann manifolds and developed an AO-RGD algorithm, together with the low-complexity PCA-RGD algorithm.
Simulation results have demonstrated that the proposed PDC scheme can substantially reduce the fronthaul cost while maintaining competitive data-equalization performance.

\appendices


\section{Proof of Proposition~\ref{prop: Delay-Spread Property}}
\label{app: Delay-Spread Property}
From \eqref{eq. PDC compressed pilot}, pilot compression transforms the channel response of user $k$ on subcarrier $c_j\in\Jcal_c$ into
\begin{equation}
	\begin{aligned}
	\boldsymbol{\hcal}_{k,c_j}^{\Prm}
	\triangleq
	\Vb_c^{\Prm}\hb_{k,c_j}.
	\end{aligned}
	\label{eq. pilot-compressed channel response}
\end{equation}

Let $\{\widetilde{\Vb}_{\tau}^{\Prm}\}_{\tau=0}^{N_{sc}-1}$ and $\{\widetilde{\boldsymbol{\hcal}}_{k,\tau}^{\Prm}\}_{\tau=0}^{N_{sc}-1}$ denote the $N_{sc}$-point IDFTs, consistent with \eqref{eq. delay support}, of the pilot compression matrices applied over the $N_{sc}$ subcarriers and of the compressed channel, respectively.
By the convolution theorem, the frequency-domain product $\Vb_c^{\Prm}\hb_{k,c_j}$ corresponds to a circular convolution in the delay domain, i.e.,
\begin{equation}
	\begin{aligned}
		\big\{
			\widetilde{\boldsymbol{\hcal}}_{k,\tau}^{\Prm}
		\big\}_{\tau=0}^{N_{sc}-1}
		=
		\big\{
			\widetilde{\Vb}_{\tau}^{\Prm}
		\big\}_{\tau=0}^{N_{sc}-1}
		\circledast
		\big\{
			\widetilde{\hb}_{k,\tau}
		\big\}_{\tau=0}^{N_{sc}-1},
	\end{aligned}
	\label{eq. pilot compression delay convolution}
\end{equation}
where $\widetilde{\hb}_{k,\tau}=\zerobf$ for $\tau\ge T_k$.
Based on this relation, we distinguish the following two cases.
\begin{itemize}
	\item \textit{Common pilot compression:}
	If $\Vb_1^{\Prm}=\cdots=\Vb_C^{\Prm}=\Vb^{\Prm}$, the compression matrix is constant over all subcarriers, and its IDFT is $\widetilde{\Vb}_{0}^{\Prm}=\Vb^{\Prm}$ and $\widetilde{\Vb}_{\tau}^{\Prm}=\zerobf$ for $\tau\neq0$.
	Then, \eqref{eq. pilot compression delay convolution} reduces to $\widetilde{\boldsymbol{\hcal}}_{k,\tau}^{\Prm}=\Vb^{\Prm}\widetilde{\hb}_{k,\tau}$, which vanishes for $\tau\ge T_k$, and hence the delay support of the original channel is preserved for arbitrary channel realizations.
	\item \textit{Cluster-dependent pilot compression:}
	If $\Vb_c^{\Prm}\neq\Vb_{c'}^{\Prm}$ for some $c\neq c'$, the compression matrix is nonconstant over the subcarriers, and the invertibility of the IDFT implies $\widetilde{\Vb}_{\tau_0}^{\Prm}\neq\zerobf$ for some $\tau_0\neq0$.
	The nonzero delayed components of $\{\widetilde{\Vb}_{\tau}^{\Prm}\}$ introduce shifted contributions of the original channel response through the convolution in \eqref{eq. pilot compression delay convolution}, which can extend the compressed channel beyond the original delay support.
\end{itemize}
This completes the proof.
\hfill $\blacksquare$

\section{Proof of Lemma~\ref{lem: PDC full row rank}}
\label{app: PDC full row rank}

Let $\Vb$ denote $\Vb^{\Prm}$ or $\Vb_c^{\Drm}$, and let $\widetilde{\Vb}$ be a full-row-rank matrix of the same size with $\Vb=\Ab\widetilde{\Vb}$ for some $\Ab$; if $\Vb$ is rank-deficient, the inverses in \eqref{eq. Phibd_ellj and Psibd_ellc_j} and \eqref{eq. bar Psibd_cj} are replaced by pseudoinverses.
Writing $\Kb\triangleq\Vb^{\Hf}(\Vb\Xb\Vb^{\Hf})^{\dagger}\Vb$ and $\widetilde{\Kb}\triangleq\widetilde{\Vb}^{\Hf}(\widetilde{\Vb}\Xb\widetilde{\Vb}^{\Hf})^{-1}\widetilde{\Vb}$ for $\Xb\succ\zerobf$, we have $\Kb\Xb\Kb=\widetilde{\Kb}\Xb\Kb=\Kb$ and $\widetilde{\Kb}\Xb\widetilde{\Kb}=\widetilde{\Kb}$, and hence
\begin{subequations}
	\begin{align}
	&\widetilde{\Kb}-\Kb
	 =
	(\widetilde{\Kb}-\Kb)\Xb(\widetilde{\Kb}-\Kb)
	\succeq
	\zerobf,
	\\
	&(\widetilde{\Kb}-\Kb)\Xb\Kb
	 =
	\zerobf.
	\end{align}
	\label{eq. app matrix fractional monotonicity}%
\end{subequations}
In the following, the quantities associated with $\widetilde{\Vb}$ are denoted by a tilde for brevity.

\begin{itemize}  
	\item \textit{Data compression:} 
	With $\Vb=\Vb_c^{\Drm}$ and $\Xb=\Pibd_{c_j}$, \eqref{eq. app matrix fractional monotonicity} gives $\widetilde{\bar{\Psibd}}_{c_j}\succeq\bar{\Psibd}_{c_j}$, while $\Phibd_{c_j}$ does not depend on $\Vb_c^{\Drm}$.
	Since $\tr[(\Ib_L+\Phibd_{c_j}^{\Hf}\bar{\Psibd}_{c_j}\Phibd_{c_j})^{-1}]$ is nonincreasing in $\bar{\Psibd}_{c_j}$, replacing $\Vb_c^{\Drm}$ by $\widetilde{\Vb}_c^{\Drm}$ does not increase $\Ebb[\textrm{MSE}_{c_j}\mid\Ycal_{c_j}]$.

	\item 
	\textit{Pilot compression:} Let $\Vb_c^{\Drm}$ have full row rank, and let $\Kb_{\ell}$ and $\widetilde{\Kb}_{\ell}$ be obtained with $\Vb=\Vb^{\Prm}$ and $\Xb=\Tb_{\ell,c_j}^{\mathrm{res}}$.
	By \eqref{eq. Phibd_ellj and Psibd_ellc_j}, replacing $\Vb^{\Prm}$ by $\widetilde{\Vb}^{\Prm}$ yields
	\begin{subequations}
		\begin{align}
		\widetilde{\Phibd}_{c_j}
		&=
		\Phibd_{c_j}+\mathsmaller{\sum\limits_{\ell=1}^{L}}\Sb_{\ell,c_j}^{\mathrm{res}}(\widetilde{\Kb}_{\ell}-\Kb_{\ell})\bar{\yb}_{\ell,c_j}^{\Wrm,\mathrm{res}}\eb_{\ell}^{\Tf},
		\label{eq. app tilde Phibd_cj}
		\\
		\widetilde{\Pibd}_{c_j}
		&=
		\Pibd_{c_j}-\mathsmaller{\sum\limits_{\ell=1}^{L}}\Sb_{\ell,c_j}^{\mathrm{res}}(\widetilde{\Kb}_{\ell}-\Kb_{\ell})(\Sb_{\ell,c_j}^{\mathrm{res}})^{\Hf}.
		\label{eq. app tilde Pibd_cj}
		\end{align}
	\end{subequations}
	By $(\widetilde{\Kb}_{\ell}-\Kb_{\ell})\Tb_{\ell,c_j}^{\mathrm{res}}\Kb_{\ell}=\zerobf$, it holds that
	\begin{subequations}
		\begin{align}
		\Ebb
		\big[
			\widetilde{\Phibd}_{c_j}
			\mid
			\Phibd_{c_j},\Ycal_{c_j}
		\big]
		& =
		\Phibd_{c_j},
		\\
		\Ebb\big[
			\widetilde{\Phibd}_{c_j}
			\widetilde{\Phibd}_{c_j}^{\Hf}
			+
			\widetilde{\Pibd}_{c_j}
			\mid
			\Phibd_{c_j},\Ycal_{c_j}
		\big]
		&=
		\Phibd_{c_j}\Phibd_{c_j}^{\Hf}+\Pibd_{c_j}.
		\end{align}
	\end{subequations}
	Since \eqref{eq. PDC instantaneous structured MSE eq-2} is jointly concave in $\Vb_c^{\Drm}\Phibd_{c_j}$ and $\Vb_c^{\Drm}(\Phibd_{c_j}\Phibd_{c_j}^{\Hf}+\Pibd_{c_j})(\Vb_c^{\Drm})^{\Hf}$, Jensen's inequality and the tower property \cite{durrett2019probability, boyd2004convex} imply that replacing $\Vb^{\Prm}$ by $\widetilde{\Vb}^{\Prm}$ does not increase $\Ebb[\textrm{MSE}_{c_j}\mid\Ycal_{c_j}]$.

\end{itemize}

Combining the two cases completes the proof.
\hfill $\blacksquare$

\section{Derivation of \eqref{eq. Mb_cj}}
\label{appendix:Mb_cj}

By \eqref{eq. Phibd_cj}, we write $\Phibd_{c_j}=\widehat{\Hb}_{c_j}^{\mathrm{ref}}+\Phibd_{c_j}^{\mathrm{res}}$, where the $\ell$-th column of $\Phibd_{c_j}^{\mathrm{res}}$ is $\varphibd_{\ell,c_j}^{\mathrm{res}}=\Sb_{\ell,c_j}^{\mathrm{res}}(\Vb^{\Prm})^{\Hf}(\boldsymbol{\Tcal}_{\ell,c_j}^{\mathrm{res}})^{-1}\Vb^{\Prm}\bar{\yb}_{\ell,c_j}^{\Wrm,\mathrm{res}}$.
Since $\widehat{\Hb}_{c_j}^{\mathrm{ref}}$ is deterministic given $\Ycal_{c_j}$ and $\Ebb[\varphibd_{\ell,c_j}^{\mathrm{res}}\mid\Ycal_{c_j}]=\zerobf$, we have
\begin{equation}  
	\begin{aligned}
		&
		\Ebb
		\big[
			\Phibd_{c_j}^{\Hf}
			\bar{\Psibd}_{c_j}
			\Phibd_{c_j}
			\mid
			\Ycal_{c_j}
		\big]
		\\
		= \,&
		(\widehat{\Hb}_{c_j}^{\mathrm{ref}})^\Hf
		\bar{\Psibd}_{c_j}
		\widehat{\Hb}_{c_j}^{\mathrm{ref}}
		+
		\Ebb
		\big[
			(\Phibd_{c_j}^{\mathrm{res}})^\Hf
			\bar{\Psibd}_{c_j}
			\Phibd_{c_j}^{\mathrm{res}}
			\mid
			\Ycal_{c_j}
		\big],
	\end{aligned}
	\label{eq. E_Phi_bar_Psi_Phi}%
\end{equation}
where the $(k,\ell)$-th element of the last term in the RHS of \eqref{eq. E_Phi_bar_Psi_Phi} is $\tr\big[\bar{\Psibd}_{c_j}\Ebb\big[\varphibd_{\ell,c_j}^{\mathrm{res}}(\varphibd_{k,c_j}^{\mathrm{res}})^\Hf\mid\Ycal_{c_j}\big]\big]$.

By \eqref{eq. Psibd_ellc_j}, it holds that
\begin{subequations}  
	\begin{align}
		&
		\Ebb
		\big[
			\varphibd_{\ell,c_j}^{\mathrm{res}}
			(\varphibd_{\ell,c_j}^{\mathrm{res}})^\Hf
			\mid 
			\Ycal_{c_j}
		\big]
		\\
		= \ &
		\Sb_{\ell,c_j}^{\mathrm{res}}
		(\Vb^{\Prm})^{\Hf}
		(\boldsymbol{\Tcal}_{\ell,c_j}^{\mathrm{res}})^{-1}
		\Vb^{\Prm}
		(\Sb_{\ell,c_j}^{\mathrm{res}})^\Hf
		\\
		= \ &
		\Rb_{\ell,c_j}^{\mathrm{res}}
		-
		\Psibd_{\ell,c_j}
	\end{align} \label{eq. E_varphi_varphi}%
\end{subequations}
while $\Ebb\big[\varphibd_{\ell,c_j}^{\mathrm{res}}(\varphibd_{k,c_j}^{\mathrm{res}})^\Hf\mid\Ycal_{c_j}\big]=\zerobf$, $\forall k\neq\ell$, since the reference channels and innovation components of different users are mutually uncorrelated.
Substituting \eqref{eq. E_varphi_varphi} into \eqref{eq. E_Phi_bar_Psi_Phi} yields \eqref{eq. Mb_cj}.

\section{Proof of Proposition~\ref{prop: surrogate}}
\label{appendix:surrogate}

Since the function $f(\Xb)\triangleq\tr[(\Ib_L+\Xb)^{-1}]$ is convex over the set of Hermitian positive semidefinite matrices, applying Jensen's inequality to \eqref{eq. PDC instantaneous structured MSE eq-3} yields
\begin{equation}
	\begin{aligned}
		\Ebb
		\big[
			\textrm{MSE}_{c_j}
			\mid
			\Ycal_{c_j}
		\big]
		\geq
		f(\Mb_{c_j})
		=
		\overline{\textrm{MSE}}_{c_j}.
	\end{aligned}
	\label{eq. app surrogate lower bound}
\end{equation}

To bound the gap in \eqref{eq. app surrogate lower bound}, consider the LMMSE equalizer based solely on the reference observations, for which $\Phibd_{c_j}$ and $\Psibd_{\ell,c_j}$ in \eqref{eq. Phibd_ellj and Psibd_ellc_j} reduce to $\widehat{\Hb}_{c_j}^{\mathrm{ref}}$ and $\Rb_{\ell,c_j}^{\mathrm{res}}$, respectively.

Correspondingly, define
\begin{subequations}
	\begin{align}
		\Mb_{c_j}^{\mathrm{ref}}
		\triangleq \ &
		\Ebb
		\big[
			(\widehat{\Hb}_{c_j}^{\mathrm{ref}})^{\Hf}
			\bar{\Psibd}_{c_j}^{\mathrm{ref}}
			\widehat{\Hb}_{c_j}^{\mathrm{ref}}
			\mid
			\Ycal_{c_j}
		\big]
		\label{eq. app M ref-eq1}
		\\
		= \ &
		(\widehat{\Hb}_{c_j}^{\mathrm{ref}})^{\Hf}
		\bar{\Psibd}_{c_j}^{\mathrm{ref}}
		\widehat{\Hb}_{c_j}^{\mathrm{ref}},
		\label{eq. app M ref-eq2}
	\end{align}
	\label{eq. app M ref}%
\end{subequations}
where $\bar{\Psibd}_{c_j}^{\mathrm{ref}}\triangleq(\Vb_c^{\Drm})^{\Hf}\big(\Vb_c^{\Drm}\Pibd_{c_j}^{\mathrm{ref}}(\Vb_c^{\Drm})^{\Hf}\big)^{-1}\Vb_c^{\Drm}$ with $\Pibd_{c_j}^{\mathrm{ref}}\triangleq\sum_{\ell=1}^{L}\Rb_{\ell,c_j}^{\mathrm{res}}+\sigma_{c_j,\Drm}^{2}\Ib_M$, and \eqref{eq. app M ref-eq2} follows from the fact that $\widehat{\Hb}_{c_j}^{\mathrm{ref}}$ is deterministic given $\Ycal_{c_j}$.

Let $\Delta\Pibd_{c_j}\!\triangleq\!\Pibd_{c_j}^{\mathrm{ref}}-\Pibd_{c_j}=\sum_{\ell=1}^{L}(\Rb_{\ell,c_j}^{\mathrm{res}}\!-\Psibd_{\ell,c_j})\succeq\zerobf$, which implies $\bar{\Psibd}_{c_j}\succeq\bar{\Psibd}_{c_j}^{\mathrm{ref}}$ and $\Mb_{c_j}\succeq\Mb_{c_j}^{\mathrm{ref}}$.
Then, we have
\begin{subequations}
	\begin{align}
		&
		\Ebb
		\big[
			\textrm{MSE}_{c_j}
			\mid
			\Ycal_{c_j}
		\big]
		-
		\overline{\textrm{MSE}}_{c_j}
		\label{eq. app gap bound 1-eq1}
		\\
		\leq \ &
		f(\Mb_{c_j}^{\mathrm{ref}})
		-
		f(\Mb_{c_j})
		\label{eq. app gap bound 1-eq2}
		\\
		\leq \ &
		\tr
		\big[
			(\Ib_L+\Mb_{c_j}^{\mathrm{ref}})^{-2}
			(\Mb_{c_j}-\Mb_{c_j}^{\mathrm{ref}})
		\big]
		\label{eq. app gap bound 1-eq3}
		\\
		\leq \ &
		\tr(\Mb_{c_j}-\Mb_{c_j}^{\mathrm{ref}})
		\label{eq. app gap bound 1-eq4}
		\\
		= \ &
		\tr
		\big[
			(\widehat{\Hb}_{c_j}^{\mathrm{ref}})^{\Hf}
			(
				\bar{\Psibd}_{c_j}
				-
				\bar{\Psibd}_{c_j}^{\mathrm{ref}}
			)
			\widehat{\Hb}_{c_j}^{\mathrm{ref}}
		\big]
		+
		\tr(\bar{\Psibd}_{c_j}\Delta\Pibd_{c_j}),
		\label{eq. app gap bound 1-eq5}
	\end{align}
	\label{eq. app gap bound 1}%
\end{subequations}
where \eqref{eq. app gap bound 1-eq2} follows from the optimality of the LMMSE equalization; \eqref{eq. app gap bound 1-eq3} is due to the convexity of $f$; and \eqref{eq. app gap bound 1-eq5} follows from \eqref{eq. Mb_cj} and $\sum_{\ell=1}^{L}\delta_{\ell,c_j}=\tr(\bar{\Psibd}_{c_j}\Delta\Pibd_{c_j})$.

Note that $\Pibd_{c_j}^{\mathrm{ref}}\succeq\Pibd_{c_j}\succeq\sigma_{c_j,\Drm}^{2}\Ib_M$, which implies
\begin{equation}
	\begin{aligned}[b]
		\bar{\Psibd}_{c_j}^{\mathrm{ref}}
		\preceq
		\bar{\Psibd}_{c_j}
		\preceq
		\sigma_{c_j,\Drm}^{-2}
		(\Vb_c^{\Drm})^{\Hf}
		\big(
			\Vb_c^{\Drm}
			(\Vb_c^{\Drm})^{\Hf}
		\big)^{-1}
		\Vb_c^{\Drm}\preceq
		\sigma_{c_j,\Drm}^{-2}\Ib_M.
	\end{aligned}
	\label{eq. app bar Psi bound}
\end{equation}

Moreover, by $\Ab^{-1}-\Bb^{-1}=\Ab^{-1}(\Bb-\Ab)\Bb^{-1}$, we have $\bar{\Psibd}_{c_j}-\bar{\Psibd}_{c_j}^{\mathrm{ref}}=\bar{\Psibd}_{c_j}\Delta\Pibd_{c_j}\bar{\Psibd}_{c_j}^{\mathrm{ref}}$.
Therefore, the RHS of \eqref{eq. app gap bound 1} can be further bounded as
\begin{subequations}
	\begin{align}
		&
		\tr
		\big[
			(\widehat{\Hb}_{c_j}^{\mathrm{ref}})^{\Hf}
			(
				\bar{\Psibd}_{c_j}
				-
				\bar{\Psibd}_{c_j}^{\mathrm{ref}}
			)
			\widehat{\Hb}_{c_j}^{\mathrm{ref}}
		\big]
		+
		\tr(\bar{\Psibd}_{c_j}\Delta\Pibd_{c_j})
		\label{eq. app gap bound 2-eq1}
		\\
		\leq \ &
		\|\widehat{\Hb}_{c_j}^{\mathrm{ref}}\|_F^2
		\|
			\bar{\Psibd}_{c_j}
			-
			\bar{\Psibd}_{c_j}^{\mathrm{ref}}
		\|_2
		+
		\tr(\bar{\Psibd}_{c_j}\Delta\Pibd_{c_j})
		\label{eq. app gap bound 2-eq2}
		\\
		= \ &
		\|\widehat{\Hb}_{c_j}^{\mathrm{ref}}\|_F^2
		\|
			\bar{\Psibd}_{c_j}
			\Delta\Pibd_{c_j}
			\bar{\Psibd}_{c_j}^{\mathrm{ref}}
		\|_2
		+
		\tr(\bar{\Psibd}_{c_j}\Delta\Pibd_{c_j})
		\label{eq. app gap bound 2-eq3}
		\\
		\leq \ &
		\sigma_{c_j,\Drm}^{-4} \|\widehat{\Hb}_{c_j}^{\mathrm{ref}}\|_F^2
		\|\Delta\Pibd_{c_j}\|_2
		+
		\sigma_{c_j,\Drm}^{-2}\tr(\Delta\Pibd_{c_j})
		\label{eq. app gap bound 2-eq4}
		\\
		\leq \ &
		\big(
			\sigma_{c_j,\Drm}^{-2}
			+
			\sigma_{c_j,\Drm}^{-4} \|\widehat{\Hb}_{c_j}^{\mathrm{ref}}\|_F^2
		\big)
		\tr(\Delta\Pibd_{c_j})
		\label{eq. app gap bound 2-eq5}
		\\
		\leq \ &
		\eta_{c_j}
		\mathsmaller{\sum\limits_{\ell=1}^{L}}
		\tr(\Rb_{\ell,c_j}^{\mathrm{res}})
		=
		\epsilon_{c_j},
		\label{eq. app gap bound 2-eq6}
	\end{align}
	\label{eq. app gap bound 2}%
\end{subequations}
where \eqref{eq. app gap bound 2-eq2} follows from $\tr(\Ab^\Hf \Bb \Ab) \leq \|\Ab\|_F^2 \|\Bb\|_2 $, $\forall \Bb \succeq \zerobf$; 
\eqref{eq. app gap bound 2-eq4} is obtained by using $\|\Ab\Bb\Cb\|_2\leq\|\Ab\|_2\|\Bb\|_2\|\Cb\|_2$ and \eqref{eq. app bar Psi bound};
\eqref{eq. app gap bound 2-eq5} follows from $\| \Ab \|_2 \leq\tr(\Ab)$, $\forall \Ab\succeq\zerobf$; 
and \eqref{eq. app gap bound 2-eq6} is due to $\Delta\Pibd_{c_j}\preceq\sum_{\ell=1}^{L}\Rb_{\ell,c_j}^{\mathrm{res}}$.
Combining \eqref{eq. app surrogate lower bound}, \eqref{eq. app gap bound 1} and \eqref{eq. app gap bound 2} completes the proof of Proposition~\ref{prop: surrogate}.
\hfill $\blacksquare$

\section{Proof of Proposition~\ref{prop: PDC left invariance}}
\label{app: PDC left invariance}

We first consider the pilot compression matrix.
For any nonsingular $\Lb^{\Prm}$, substituting $\Lb^{\Prm}\Vb^{\Prm}$ into \eqref{eq. pilot matrix fractional mapping} gives
\begin{subequations}
	\begin{align}
		&
		\Kb_{\ell,c_j}^{\Prm}
		\big(
			\Lb^{\Prm}
			\Vb^{\Prm}
		\big)
		\\
		= \, &
		(\Lb^{\Prm}\Vb^{\Prm})^{\Hf}
		\big(
			\Lb^{\Prm}
			\Vb^{\Prm}
			\Tb_{\ell,c_j}^{\mathrm{res}}
			(\Lb^{\Prm}\Vb^{\Prm})^{\Hf}
		\big)^{-1}
		\Lb^{\Prm}\Vb^{\Prm}
		\\
		= \, &
		(\Vb^{\Prm})^{\Hf}
		\big(
			\Vb^{\Prm}
			\Tb_{\ell,c_j}^{\mathrm{res}}
			(\Vb^{\Prm})^{\Hf}
		\big)^{-1}
		\Vb^{\Prm}
		\\
		= \, &
		\Kb_{\ell,c_j}^{\Prm}
		\big(
			\Vb^{\Prm}
		\big).
	\end{align}
	\label{eq. pilot K left invariance}%
\end{subequations}
It follows from \eqref{eq. Psibd_ellc_j}, \eqref{eq. bar Psibd_cj}, and \eqref{eq. Mb_cj} that $\Psibd_{\ell,c_j}$, $\bar{\Psibd}_{c_j}$, and $\Mb_{c_j}$ remain unchanged under the transformation $\Vb^{\Prm}\mapsto\Lb^{\Prm}\Vb^{\Prm}$.

Similarly, for any nonsingular $\Lb^{\Drm}$, the data-side matrix-fractional term satisfies $\Kb_{c_j}^{\Drm}\big(\Lb^{\Drm}\Vb_c^{\Drm}\big) = \Kb_{c_j}^{\Drm}\big(\Vb_c^{\Drm}\big)$, which follows from the same matrix-inverse identity used in \eqref{eq. pilot K left invariance}, and $\overline{\textrm{MSE}}_{c_j}$ remains unchanged.
This completes the proof.
\hfill $\blacksquare$


\section{Euclidean Gradient for AO-RGD}
\label{app: Euclidean gradient derivation}

\subsection{Gradient w.r.t. $\Vb_c^{\Drm}$}

For fixed $\Vb^{\Prm}$, let $\Eb_{c_j}\triangleq\big(\Vb_c^{\Drm}\Pibd_{c_j}(\Vb_c^{\Drm})^{\Hf}\big)^{-1}$.
Applying $\drm(\Xb^{-1})=-\Xb^{-1}(\drm\Xb)\Xb^{-1}$ to \eqref{eq. PDC approximate MSE} yields
\begin{equation}
    \begin{aligned}
        \nabla_{\Vb_c^{\Drm}}F
        \!=
        2
		\mathsmaller{\sum\limits_{j=1}^{|\Jcal_c|}}
        \big[
        \Eb_{c_j}\Vb_c^{\Drm}
        \Ab_{c_j}
        (\Vb_c^{\Drm})^{\Hf}
        \Eb_{c_j}\Vb_c^{\Drm}\Pibd_{c_j}
        \!-\!
        \Eb_{c_j}\Vb_c^{\Drm}
        \Ab_{c_j}
        \big],
    \end{aligned}
    \label{eq. app VD gradient}
\end{equation}
where $\Ab_{c_j}\triangleq\widehat{\Hb}_{c_j}^{\mathrm{ref}}\Lambdabd_{c_j}(\widehat{\Hb}_{c_j}^{\mathrm{ref}})^{\Hf}+\mathsmaller{\sum\limits_{\ell=1}^{L}}[\Lambdabd_{c_j}]_{\ell,\ell}\big(\Rb_{\ell,c_j}^{\mathrm{res}}-\Psibd_{\ell,c_j}\big)$ and $\Lambdabd_{c_j}\triangleq(\Ib_L+\Mb_{c_j})^{-2}$.

\subsection{Gradient w.r.t. $\Vb^{\Prm}$}

For fixed $\{\Vb_c^{\Drm}\}$, the $c_j$-th term of $F$ is $F_{c_j}=\tr\big[(\Ib_L+\Mb_{c_j})^{-1}\big]$.
It follows from \eqref{eq. Psibd_ellc_j} and \eqref{eq. bar Psibd_cj} that
\begin{subequations}
    \begin{align}
        \drm\Psibd_{\ell,c_j}
        &=
        -
        \Sb_{\ell,c_j}^{\mathrm{res}}
        \drm
        \big[
            \Kb_{\ell,c_j}^{\Prm}
            (\Vb^{\Prm})
        \big]
        (\Sb_{\ell,c_j}^{\mathrm{res}})^{\Hf},
        \\
        \drm\bar{\Psibd}_{c_j}
        &=
        -
        \bar{\Psibd}_{c_j}
        \Big(
            \mathsmaller{\sum\limits_{\ell=1}^{L}}
            \drm\Psibd_{\ell,c_j}
        \Big)
        \bar{\Psibd}_{c_j}.
    \end{align}
    \label{eq. app VP Psi differentials}
\end{subequations}

Thus, using \eqref{eq. Mb_cj}, the differential of $F_{c_j}$ is given by
\begin{subequations}
    \begin{align}
        \drm F_{c_j}
        &=
        -
        \tr
        \big[
            \Lambdabd_{c_j}
            \drm\Mb_{c_j}
        \big]
        \\
        &=
        \mathsmaller{\sum\limits_{\ell=1}^{L}}
        \tr
        \Big[
            \big(
                \bar{\Psibd}_{c_j}
                \Ab_{c_j}
                \bar{\Psibd}_{c_j}
                +
                [\Lambdabd_{c_j}]_{\ell,\ell}
                \bar{\Psibd}_{c_j}
            \big)
            \drm\Psibd_{\ell,c_j}
        \Big].
    \end{align}
    \label{eq. app VP differential 1}
\end{subequations}

Then, the Euclidean gradient w.r.t. $\Vb^{\Prm}$ is given by
\begin{equation}
    \begin{aligned}
        \nabla_{\Vb^{\Prm}}F
        = \ & 
        2
		\mathsmaller{\sum\limits_{c=1}^{C}}
		\mathsmaller{\sum\limits_{j=1}^{|\Jcal_c|}}
        \mathsmaller{\sum\limits_{\ell=1}^{L}}
        (\Vb^{\Prm}\Tb_{\ell,c_j}^{\mathrm{res}}(\Vb^{\Prm})^{\Hf})^{-1}
        \Vb^{\Prm}
        \Gammabd_{\ell,c_j}
		\\
		& \qquad\qquad\qquad
		\times
        \big[
            \Kb_{\ell,c_j}^{\Prm} (\Vb^{\Prm})
            \Tb_{\ell,c_j}^{\mathrm{res}}
			-
			\Ib_M
        \big],
    \end{aligned}
    \label{eq. app VP gradient}
\end{equation}
where $\Gammabd_{\ell,c_j} \triangleq (\Sb_{\ell,c_j}^{\mathrm{res}})^{\Hf} \big( \bar{\Psibd}_{c_j} \Ab_{c_j} \bar{\Psibd}_{c_j} + [\Lambdabd_{c_j}]_{\ell,\ell} \bar{\Psibd}_{c_j} \big) \Sb_{\ell,c_j}^{\mathrm{res}}$.


\begin{thebibliography}{1}

\bibitem{larsson2014massive}
E. G. Larsson, O. Edfors, F. Tufvesson, and T. L. Marzetta, ``Massive MIMO for next generation wireless systems,'' \textit{IEEE Commun. Mag.}, vol.~52, no.~2, pp.~186--195, Feb.~2014.

\bibitem{bjornson2019massive}
E. Bj\"{o}rnson, L. Sanguinetti, H. Wymeersch, J. Hoydis, and T. L. Marzetta,
``Massive MIMO is a reality---What is next? Five promising research directions for antenna arrays,''
\textit{Digital Signal Processing}, vol. 94, pp. 3--20, Nov. 2019.

\bibitem{chataut2020massive}
R. Chataut and R. Akl,
``Massive MIMO systems for 5G and beyond networks---Overview, recent trends, challenges, and future research direction,''
\textit{Sensors}, vol. 20, no. 10, Art. no. 2753, May 2020.

\bibitem{lu2014overview}
L. Lu, G. Y. Li, A. L. Swindlehurst, A. Ashikhmin, and R. Zhang, ``An overview of massive MIMO: Benefits and challenges,'' \textit{IEEE J. Sel. Topics Signal Process.}, vol.~8, no.~5, pp.~742--758, Oct.~2014.

\bibitem{xu2025distributed}
Y. Xu, E. G. Larsson, E. A. Jorswieck, X. Li, S. Jin and T. -H. Chang, ``Distributed Signal Processing for Extremely Large-Scale Antenna Array Systems: State-of-the-Art and Future Directions,'' \textit{IEEE J. Sel. Topics Signal Process.}, vol.~19, no.~2, pp.~304--330, Mar.~2025.


\bibitem{wu2015cloud}
J. Wu, Z. Zhang, Y. Hong, and Y. Wen, ``Cloud radio access network (C-RAN): A primer,'' \textit{IEEE Netw.}, vol.~29, no.~1, pp.~35--41, Jan.~2015.

\bibitem{li2017decentralized}
K. Li, R. R. Sharan, Y. Chen, T. Goldstein, J. R. Cavallaro, and C. Studer, ``Decentralized baseband processing for massive MU-MIMO systems,'' \textit{IEEE J. Emerging Sel. Top. Circuits Syst.}, vol.~7, no.~4, pp.~491--507, Dec.~2017.

\bibitem{xu2023low}
Y. Xu, B. Wang, E. Song, Q. Shi and T. -H. Chang, ``Low-Complexity Channel Estimation for Massive MIMO Systems With Decentralized Baseband Processing,'' \textit{IEEE Trans. Signal Process.}, vol. 71, pp. 2728--2743, 2023.

\bibitem{jeon2019decentralized}
C. Jeon, K. Li, J. R. Cavallaro, and C. Studer, ``Decentralized equalization with feedforward architectures for massive MU-MIMO,'' \textit{IEEE Trans. Signal Process.}, vol.~67, no.~17, pp.~4418--4432, Sept.~2019.

\bibitem{sanchez2019decentralized}
J. R. S\'{a}nchez, F. Rusek, O. Edfors, M. Sarajli\'{c}, and L. Liu, ``Decentralized massive MIMO processing exploring daisy-chain architecture and recursive algorithms,'' \textit{IEEE Trans. Signal Process.}, vol.~68, pp.~687--700, 2020.

\bibitem{alegria2021wax}
J. V. Alegria, F. Rusek, and O. Edfors, ``Trade-offs in decentralized multi-antenna architectures: The WAX decomposition,'' \textit{IEEE Trans. Signal Process.}, vol.~69, pp.~3627--3641, 2021.

\bibitem{park2013joint}
S.-H. Park, O. Simeone, O. Sahin, and S. Shamai, ``Joint decompression and decoding for cloud radio access networks,'' \textit{IEEE Signal Process. Lett.}, vol.~20, no.~5, pp.~503--506, May 2013.

\bibitem{zhou2014optimized}
Y. Zhou and W. Yu, ``Optimized backhaul compression for uplink cloud radio access network,'' \textit{IEEE J. Sel. Areas Commun.}, vol.~32, no.~6, pp.~1295--1307, 2014.

\bibitem{zhou2016fronthaul}
Y. Zhou and W. Yu, ``Fronthaul compression and transmit beamforming optimization for multi-antenna uplink C-RAN,'' \textit{IEEE Trans. Signal Process.}, vol.~64, no.~16, pp.~4138--4151, Aug.~2016.


\bibitem{park2025scalable}
S. Park, A. H. Gokceoglu, L. Wang, and O. Simeone,
``Scalable multivariate fronthaul quantization for cell-free massive MIMO,''
\textit{IEEE Trans. Signal Process.}, vol.~73, pp.~1658--1673, 2025.

\bibitem{sohrabi2022learning}
F. Sohrabi, T. Jiang, and W. Yu, ``Learning progressive distributed compression strategies from local channel state information,'' \textit{IEEE J. Sel. Topics Signal Process.}, vol.~16, no.~3, pp.~573--584, Apr.~2022.

\bibitem{qiao2023learning}
R. Qiao, T. Jiang, and W. Yu, ``Learning-based fronthaul compression for uplink cloud radio access networks,'' in \textit{Proc. IEEE Int. Conf. Commun. (ICC)}, Rome, Italy, May~2023, pp.~5928--5933.

\bibitem{qiao2024meta}
R. Qiao, T. Jiang, and W. Yu, ``Meta-learning-based fronthaul compression for cloud radio access networks,'' \textit{IEEE Trans. Wireless Commun.}, vol.~23, no.~9, pp.~11015--11030, Sept.~2024.

\bibitem{song2005sensors}
E. Song, Y. Zhu, and J. Zhou, ``Sensors' optimal dimensionality compression matrix in estimation fusion,'' \textit{Automatica}, vol.~41, no.~12, pp.~2131--2139, Dec.~2005.

\bibitem{schizas2007distributed}
I. D. Schizas, G. B. Giannakis, and Z.-Q. Luo, ``Distributed estimation using reduced-dimensionality sensor observations,'' \textit{IEEE Trans. Signal Process.}, vol.~55, no.~8, pp.~4284--4299, Aug.~2007.

\bibitem{zhang2019joint}
L. Zhang, D. Niu, E. Song, J. Zhou, Q. Shi, and Y. Zhu, ``Joint optimization of dimension assignment and compression in distributed estimation fusion,'' \textit{IEEE Trans. Signal Process.}, vol.~67, no.~9, pp.~2453--2468, May~2019.

\bibitem{liu2015joint}
L. Liu and R. Zhang, ``Optimized uplink transmission in multi-antenna C-RAN with spatial compression and forward,'' \textit{IEEE Trans. Signal Process.}, vol.~63, no.~19, pp.~5083--5095, Oct.~2015.

\bibitem{xu2024joint}
Y. Xu, L. Zhu, R. Shi, and T.-H. Chang, ``Joint compression and multiuser equalization for multi-carrier massive MIMO systems with decentralized baseband processing,'' \textit{IEEE Trans. Signal Process.}, vol.~72, pp.~5708--5724, 2024.

\bibitem{shi2026compression}
R. Shi, Y. Xu, and T.-H. Chang, ``Compression-based joint channel estimation and equalization in low-altitude MIMO system,'' in \textit{Proc. IEEE 14th Sensor Array and Multichannel Signal Processing Workshop (SAM)}, 2026, pp.~1--6.

\bibitem{kang2014joint}
J. Kang, O. Simeone, J. Kang, and S. Shamai (Shitz), ``Joint signal and channel state information compression for the backhaul of uplink network MIMO systems,'' \textit{IEEE Trans. Wireless Commun.}, vol.~13, no.~3, pp.~1555--1567, Mar.~2014.

\bibitem{yu2021frame}
H. Yu and J. Joung,
``Optimization of frame structure and fronthaul compression for uplink C-RAN under time-varying channels,''
\textit{IEEE Trans. Wireless Commun.}, vol.~20, no.~2, pp.~1278--1292, Feb.~2021.

\bibitem{elijah2015comprehensive}
O. Elijah, C. Y. Leow, T. A. Rahman, S. Nunoo, and S. Z. Iliya, ``A comprehensive survey of pilot contamination in massive MIMO---5G system,'' \textit{IEEE Commun. Surveys Tuts.}, vol.~18, no.~2, pp.~905--923, 2nd Quart.~2016.

\bibitem{3gpp38211}
3GPP, ``NR; Physical channels and modulation,'' 3rd Generation Partnership Project (3GPP), Technical Specification (TS) 38.211, 2023, version 17.4.0.

\bibitem{truong2013effects}
K. T. Truong and R. W. Heath, ``Effects of channel aging in massive MIMO systems,'' \textit{Journal of Communications and Networks}, vol.~15, no.~4, pp.~338--351, 2013.

\bibitem{chopra2017performance}
R. Chopra, C. R. Murthy, H. A. Suraweera, E. G. Larsson, ``Performance analysis of FDD massive MIMO systems under channel aging,'' \textit{IEEE Trans. Wireless Commun.}, vol.~17, no.~2, pp.~1094--1108, 2017.

\bibitem{liu2018massive}
X. Liu, Y. Shi, J. Zhang, K. B. Letaief, ``Massive CSI acquisition for dense cloud-RANs with spatial-temporal dynamics,'' \textit{IEEE Trans. Wireless Commun.}, vol.~17, no.~4, pp.~2557--2570, Apr.~2018.

\bibitem{yu2016alternating}
X. Yu, J. C. Shen, J. Zhang, and K. B. Letaief, ``Alternating minimization algorithms for hybrid precoding in millimeter wave MIMO systems,'' \textit{IEEE Journal of Selected Topics in Signal Processing}, vol.~10, no.~3, pp.~485--500, 2016.

\bibitem{cong2018hybrid}
J. Cong, T. Lin, and Y. Zhu, ``Hybrid MMSE beamforming for multiuser millimeter-wave communication systems,'' \textit{IEEE Commun. Lett.}, vol.~22, no.~11, pp.~2390--2393, 2018.

\bibitem{zhao2021partially}
X. Zhao, T. Lin, Y. Zhu, J. Zhang, ``Partially-connected hybrid beamforming for spectral efficiency maximization via a weighted MMSE equivalence,'' \textit{IEEE Trans. Wireless Commun.}, vol.~20, no.~12, pp.~8218--8232, Dec.~2021.

\bibitem{absil2008optimization}
P. A. Absil, R. Mahony, and R. Sepulchre, \textit{Optimization Algorithms on Matrix Manifolds}. Princeton University Press, 2008.

\bibitem{boumal2019global}
N. Boumal, P.-A. Absil, and C. Cartis, ``Global rates of convergence for nonconvex optimization on manifolds,'' \textit{IMA J. Numer. Anal.}, vol.~39, no.~1, pp.~1--33, Jan.~2019.

\bibitem{bjornson2017massive}
E. Björnson, J. Hoydis, and L. Sanguinetti, ``Massive MIMO networks: Spectral, energy, and hardware efficiency,'' \textit{Foundations and Trends in Signal Processing}, vol.~11, no.~3-4, pp.~154--655, 2017.

\bibitem{jaeckel2014quadriga}
S. Jaeckel, L. Raschkowski, K. Börner, L. Thiele, ``QuaDRiGa: A 3-D multi-cell channel model with time evolution for enabling virtual field trials,'' \textit{IEEE Trans. Antennas Propag.}, vol.~62, no.~6, pp.~3242--3256, Jun.~2014.

\bibitem{durrett2019probability}
R. Durrett, \textit{Probability: Theory and Examples}, 5th~ed. Cambridge, U.K.: Cambridge University Press, 2019.

\bibitem{boyd2004convex}
S. Boyd and L. Vandenberghe, \textit{Convex Optimization}. Cambridge, U.K.: Cambridge University Press, 2004.


\end{thebibliography}
\end{document}